# Design of new chemical entities targeting both native and H275Y mutant influenza A virus by deep reinforcement learning

**Mher Matevosyan[1,#], Vardan Harutyunyan[1,#], Narek Abelyan[1], Hamlet Khachatryan[1], Irina Tirosyan[1], Yeva Gabrielyan[1], Valter Sahakyan[1], Smbat Gevorgyan[1], Vahram Arakelov[1,2], Grigor Arakelov[1,2], Hovakim Zakaryan[1,2,*]**

[1] Denovo Sciences CJSC, H. Hakobyan 3, 0033, Yerevan, Armenia.
[2] Institute of Molecular Biology of National Academy of Sciences, E. Hasratyan 7, 0014, Yerevan, Armenia.
[#] These authors have equal contribution.
[*] E-mail: hovakimz@denovosciences.ai; Tel: +37491318036

**Abstract:** Influenza virus remains a major public health challenge due to its high morbidity and mortality and seasonal surge. Although antiviral drugs against the influenza virus are widely used as a first-line defense, the virus undergoes rapid genetic changes, resulting in the emergence of drug-resistant strains. Thus, new antiviral drugs that can outwit resistant strains are of significant importance. Herein, we used deep reinforcement learning (RL) algorithm to design new chemical entities (NCEs) that are able to bind to the native and H275Y mutant (oseltamivir-resistant) neuraminidases (NAs) of influenza A virus with better binding energy than oseltamivir. We generated 66,211 NCEs, which were prioritized based on the filtering rules, structural alerts, and synthetic accessibility. Then, 18 NCEs with better MM/PBSA scores than oseltamivir were further analyzed in molecular dynamics (MD) simulations. The MD experiments showed that 8 NCEs are able to form very stable complexes with the binding pocket of both native and H275Y mutant NAs of H1N1. Furthermore, most NCEs demonstrated much better binding affinity to group 2 (N2, N3, and N9) and influenza B virus NAs than oseltamivir, suggesting that our RL-generated chemical structures could be considered as antiviral candidates against influenza A and B viruses.

---

## 1. Introduction

Influenza virus remains a major threat to humanity due to its potential to cause pandemics with high morbidity and mortality [1,2]. According to the World Health Organization reports, the seasonal influenza virus causes up to 5 million cases of severe illness and up to 500000 deaths per year worldwide [3]. All influenza viruses are serologically classified into types A, B, C, and D based on the core protein. However, the severe disease is mostly caused by type A and B influenza viruses [4]. The socioeconomic impact of influenza pandemics ($80 billion in losses) highlights the need for efficient prevention and control of the disease [5]. Thus far, vaccines are considered to be the best way to prevent and control an influenza pandemic. However, the virus undergoes rapid genetic changes, thereby limiting the application of vaccines against newly emerging strains. For instance, in the 2017/2018 influenza season, vaccine efficacy against the H3N2 strain was about 25% [6]. Moreover, seasonal influenza vaccines do not induce potent immunity in older adults and immunocompromised individuals, leaving these at-risk groups poorly protected. For these groups, the only option is antiviral drugs that play an essential role in impeding the influenza virus disease progression.

There are currently four FDA-approved drugs that are successfully used to treat influenza virus infections, namely oseltamivir, peramivir, zanamivir, and baloxavir marboxil (BXM). Of four, three drugs (oseltamivir, peramivir, and zanamivir) represent the class of antivirals that inhibit the viral neuraminidase (NA), which is a viral envelope glycoprotein that displays sialidase activity and catalyzes the release of newly formed virions from the host cell [7,8]. However, NA-specific mutations emerge at different rates in the influenza virus, resulting in serious drug resistance [8-10]. For example, during the 2007-2008 season, H275Y mutation in NA led to the emergence of the oseltamivir-resistant influenza strain, which quickly became the predominant circulating strain globally within a few months, thereby exerting a major challenge to treatment [9]. Antiviral testing results demonstrated that the oseltamivir $IC_{50}$ (50% maximal inhibitory concentration) increased up to 1200 fold, suggesting a high-level resistance among H275Y mutant strains [11,12]. Therefore, many research teams have made significant efforts to design new effective drug candidates against both native and mutant NAs [13-16]. For instance, Hsu et al. [17] conducted a parallel in silico screening strategy and identified a new inhibitor, Remazol Brilliant Blue R, which inhibited native and mutant NAs in the low micromolar ranges. New drug candidates affecting native and mutant NAs should match the subsite characteristics of both NAs, as well as retain some other properties like drug-likeness. Thus, it is a challenging multi-objective optimization (MOO) problem where several objectives need to be adequately satisfied. Recently, computer-aided approaches including machine learning (ML) and deep learning (DL) are successfully applied to design new molecules with desired properties [18], suggesting that such approaches can be utilized to solve the MOO problem in drug discovery. ML is a method of data analysis that is able to interpret multitude of data. It is considered as one of the best options to solve problems for which various variables are available. DL is a subset of ML based on artificial neural networks that learns from data and the environment and extracts higher level features from raw input. DL demonstrates better efficiency than other ML methods (LeCun Y, Bengio Y, Hinton G. Deep learning. Nature. 2015;521(7553):436–444.). In drug discovery, DL was initially used for the development of QSAR to predict important properties like toxicity. In recent years, different DL-based generative models are employed for the automatic generation of new chemical structures. These models differ from each other by neural network architectures and molecular representations [Sousa T, Correia J, Pereira V, Rocha M. Generative Deep Learning for Targeted Compound Design. J Chem Inf Model. 2021 Nov 22;61(11):5343-5361. doi: 10.1021/acs.jcim.0c01496.]. Another subset of ML is deep RL which combines DL and RL. Recently, deep RL has seen use in creating superhuman AI in games like chess, go [Silver, D., Huang, A., Maddison, C. et al. Mastering the game of Go with deep neural networks and tree search. Nature 529, 484–489 (2016). https://doi.org/10.1038/nature16961]. Deep RL has also been used in drug discovery for hit identification and lead optimization [Zhavoronkov, A., Ivanenkov, Y.A., Aliper, A. et al. Deep learning enables rapid identification of potent DDR1 kinase inhibitors. Nat Biotechnol 37, 1038–1040 (2019). https://doi.org/10.1038/s41587-019-0224-x]. In this study, we utilized deep RL to design new chemical entities (NCEs) that can interact with native and H275Y NA with better binding properties than oseltamivir. Our RL-based drug discovery pipeline allowed us to design more than 60000 NCEs within 20 days. Then, virtually generated NCEs were prioritized based on the filtering rules, structural alerts, and synthetic accessibility. The subsequent in-depth evaluation of the most promising candidates was conducted by using molecular dynamics (MD) simulations.

## 2. Results

### *2.1 Interaction of oseltamivir with native and H275Y NA*

Molecular docking and dynamics simulation approaches have been previously used to study the interaction between oseltamivir and mutant neuraminidases [19-22]. However, since the aim of this work was to design antiviral candidates with better binding properties than oseltamivir, we performed molecular docking and dynamics simulations by using software integrated into our RL-based drug discovery pipeline. This allowed us to calculate binding free energies between native and H275Y mutant NA with oseltamivir and define thresholds for the filtration of generated NCEs. The binding free energies of protein-oseltamivir complexes were calculated by AutoDock Vina, as well as by MM/PBSA with and without molecular dynamics simulations. In all calculations, we observed that the binding free energy of oseltamivir with native NA was higher than with mutant enzyme (table 1), indicating that H275Y mutation alters the structure of NA in such a way that decreases the binding affinity of oseltamivir to mutant NA. These results are in agreement with previous studies [19,20].

### *2.2 Generation of NCEs*

We conducted three independent experiments with the same initial configuration on different random seeds. All three experiments started by modifying a benzene ring toward the more complex chemical structures as the algorithm learned. The RL algorithm generated all possible modifications of the scaffold. Then, it selected one of the modifications with the epsilon greedy policy for reward calculation. The same modification became the next structure to be modified by the algorithm. These steps were repeated multiple times until the termination condition was met. The full algorithm is presented in figure S1. Overall, more than 20000 NCEs were generated during each experiment (a total of 66211 NCEs). As shown in figure 1A, the quantitative estimate of drug-likeness (QED) of NCEs significantly increased throughout the iterations. Similar upward trends were observed for binding energy (on both native and mutant NAs) (figure 1C, D) and total reward (figure 1E). In contrast, the synthetic accessibility (SA) score remained above 0.6 which is considered as a synthetically accessible range (figure 1B) [23].

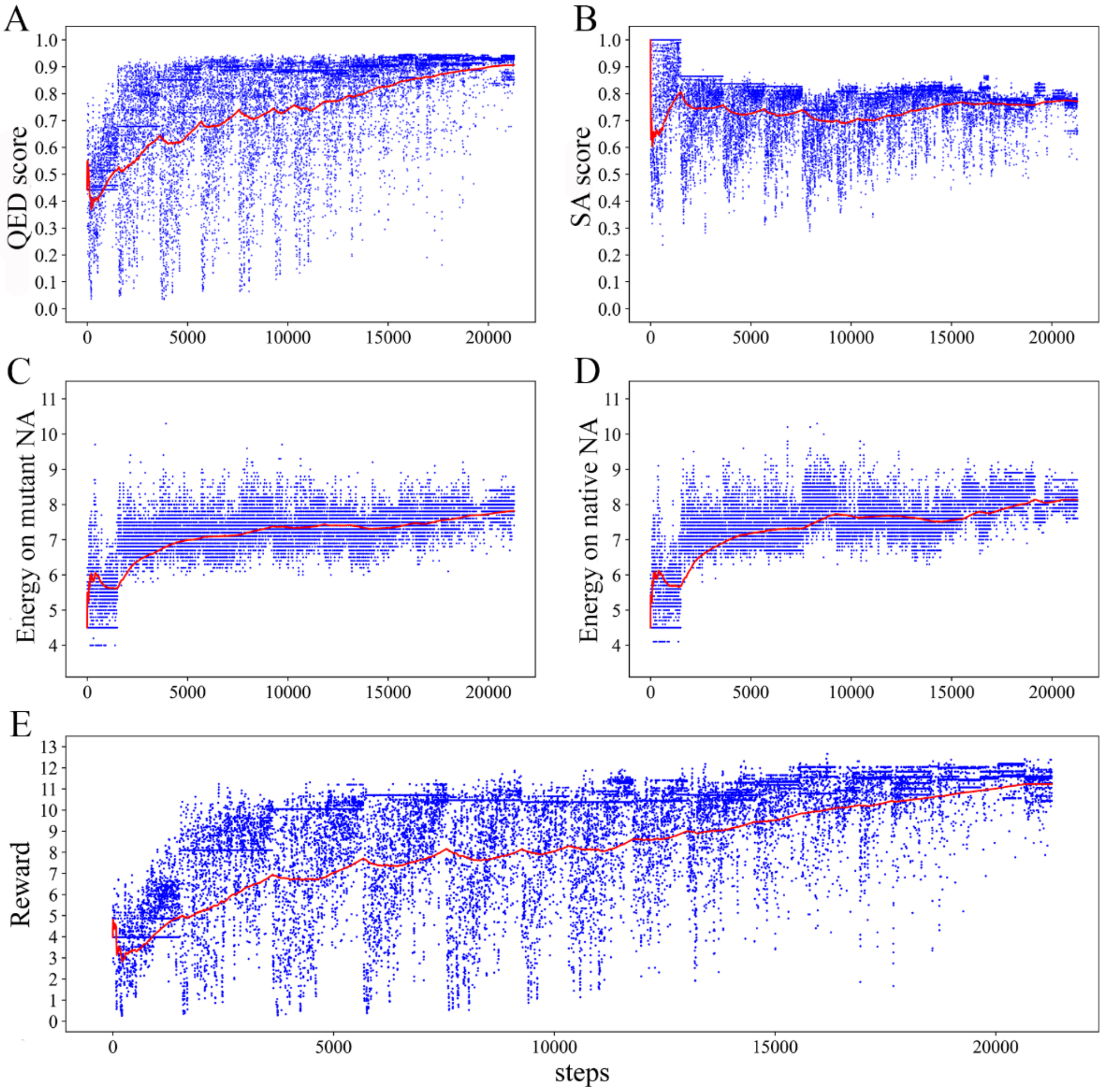

**Figure 1.** The learning dynamics of the RL algorithm in a single experiment. Changes in QED (A), SA (B), docking energies on mutant (C),native (D) NAs, and reward score (E) over the number of iterations are presented in plots. Docking scores (kcal/mol) are presented in absolute values. Blue dots represent the exact scores of each NCE for the given metric. The red line is the exponential moving average over the number of iterations.

We also analyzed each experiment's distribution of reward components and compared them to oseltamivir. As shown in figure 2A, 59.47% of generated structures had better QED values than oseltamivir (0.69). Similarly, the SA score of 60.25% of NCEs was higher than the reference drug (0.69) (figure 2B). Furthermore, the majority of generated NCEs demonstrated better binding scores with mutant and native neuraminidases than oseltamivir (87.5% and 63.6%, respectively) (figure 2C, D). Finally, more than 66% of NCEs had better rewards than oseltamivir (figure 2E). Similar results and distributions were observed for two other runs (figure S2-S5).

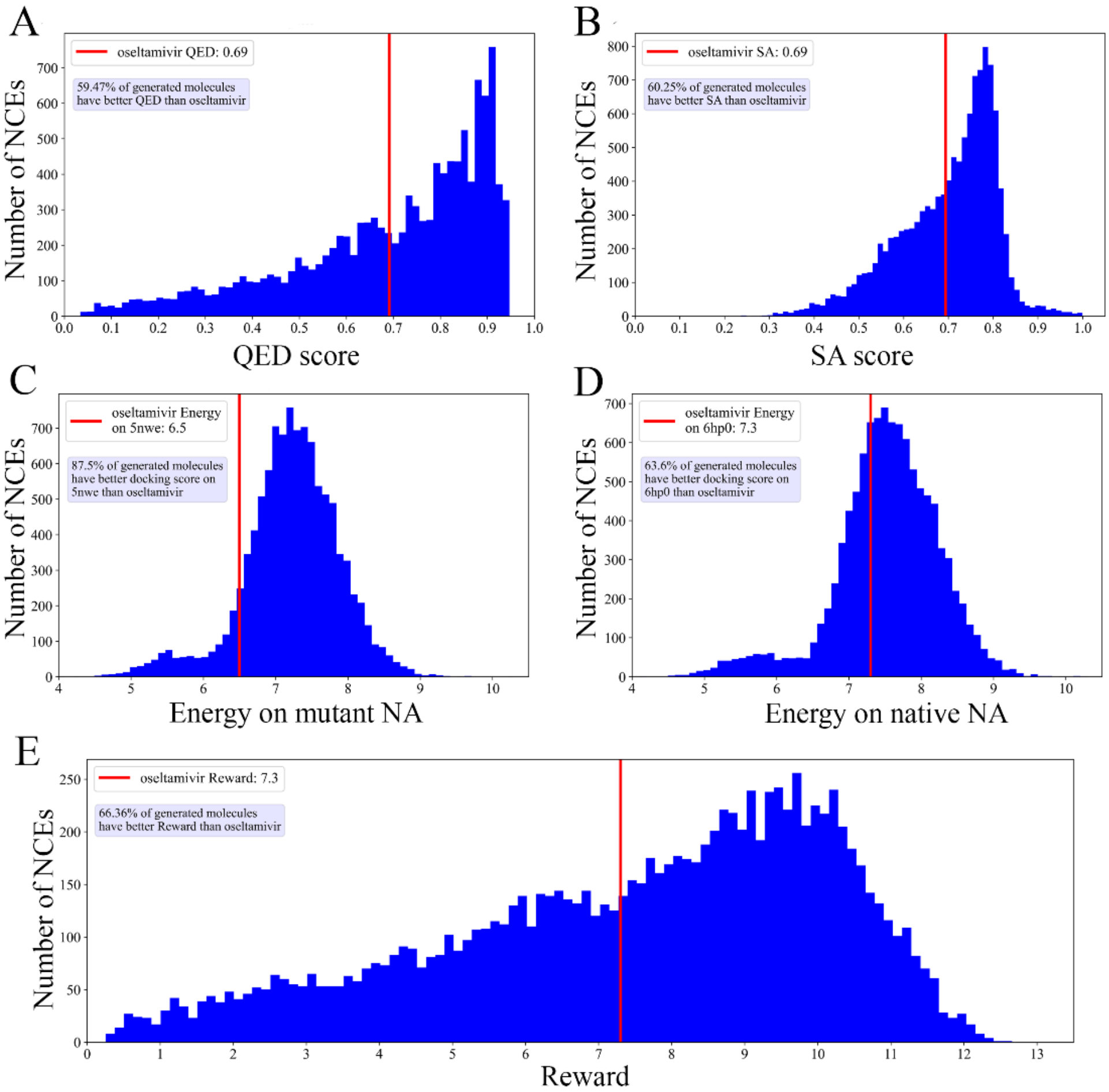

**Figure 2.** Score distribution of the generated NCEs. The histograms of QED (A), SA (B), docking energies on mutant (C) and native (D) NAs, and reward scores (E) are presented for a single experiment. The red line represents the score of oseltamivir for each metric.

### *2.3 Filtration of NCEs*

To narrow our focus on a smaller set of molecules for further analysis, we selected NCEs with higher scores in QED (> 0.69) and SA (> 0.69), as well as better docking scores on both NAs than oseltamivir with native enzyme (< -7.3 kcal/mol) (table 1) (figure 3A).

**Table 1.** Free binding energies between native and mutant neuraminidases with oseltamivir.

| Target | Molecular docking score (kcal/mol) | MM/PBSA (kcal/mol) | MM/PBSA after molecular dynamics simulations (kcal/mol) |
|---|---|---|---|
| **Native (6hp0)** | -7.3 | -12.5645 | -10.0665 |
| **H275Y mutant (5nwe)** | -6.5 | -7.5003 | -7.4549 |

This resulted in 1420 molecules. Since synthetic accessibility is a crucial prerequisite for de novo drug design, we further evaluated the synthesizability of generated molecules by AiZynthfinder retrosynthesis prediction software [24]. Although the SA score does not directly predict whether molecules are synthesizable, we observed a positive correlation between the SA score and AiZynthfinders’ predictions (figure S6). Then, we removed NCEs with no synthetic routes, thereby reducing the chemical space to 440 NCEs. We also filtered out NCEs bearing structural alerts or violating medicinal chemistry rules [25], resulting in the final 304 NCEs (figure 3A). All final candidate structures and properties are summarized in Figure 4, Table 2, and the Supplementary Materials (with the published record available at https://doi.org/10.1080/07391102.2022.2158936). We then conducted MM/PBSA calculations to estimate the binding properties with native and H275Y mutant NA for these NCEs. As shown in figure 3B, 18 NCEs exerted a better MM/PBSA score than oseltamivir against the native protein (-12.56 kcal/mol).

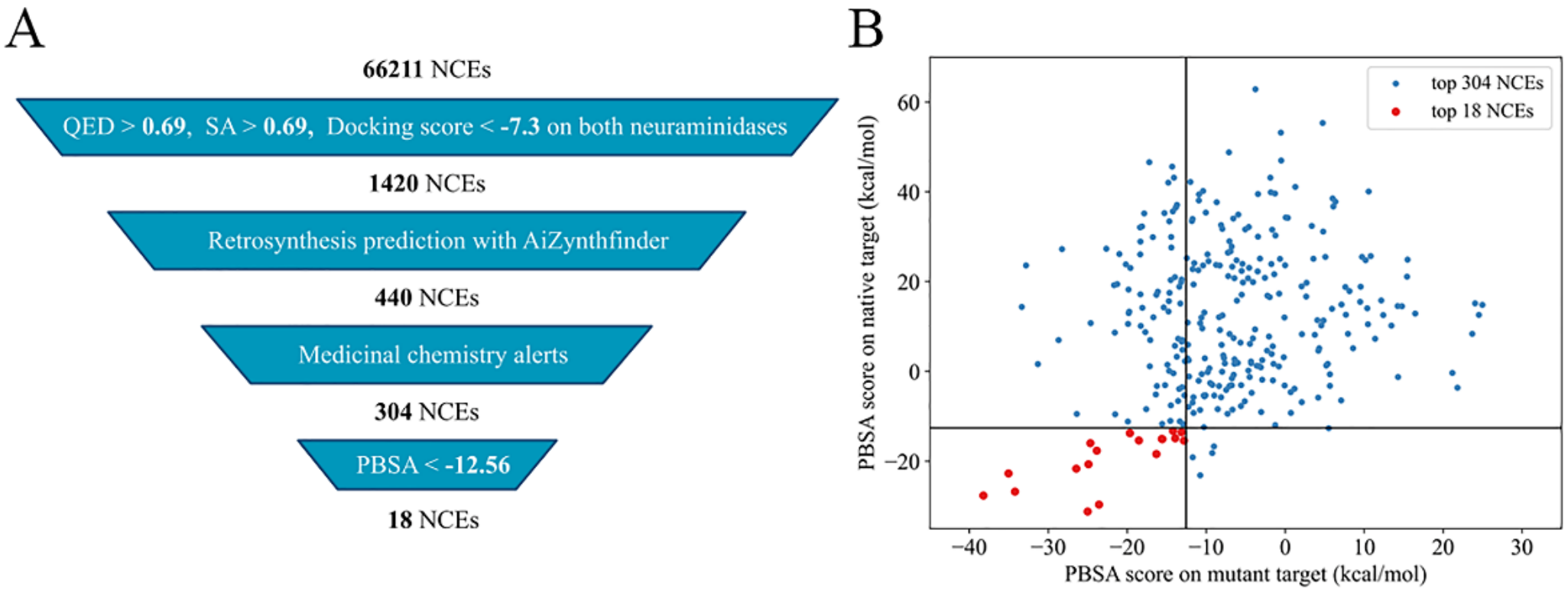

**Figure 3.** The filtration process of the generated NCEs. (A) Schematic illustration of the stages underlying filtration workflow with defined filters and thresholds. (B) The MM/PBSA scores of all 304 NCEs with native and mutant NAs. Black lines indicate the MM/PBSA score of oseltamivir (-12.56 kcal/mol) used as a threshold for the selection of top NCEs.

### *2.4 Structural and physicochemical analysis of top NCEs*

To examine the structural diversity of 304 NCEs, we used the HDBSCAN clustering algorithm with t-SNE for visualization [26,27]. Based on the clustering analysis, 304 NCEs were grouped into 13 clusters (figure 4A). All top 18 NCEs belong to 10 clusters and have non-sialic acid-like scaffolds without resemblance to sialic acid and oseltamivir (figure 4A, B). They mainly consist of 2 or 3 aromatic rings from benzene, furan, and pyrrole fragments not conjugated into one system (figure 4C). The rings are separated by methylene, ethylene, and oxymethylene linkers. The retrosynthetic analysis of all molecules from commercially available building blocks is presented in supplementary materials. Then, we assessed the chemical similarity between generated structures and compounds from the ChEMBL database. For this purpose, we used the ChEMBL search option and selected all non-sialic acid-like compounds that are active against the NA of the influenza A virus (the $IC_{50}$ < 100 uM) (table S1). The analysis revealed that there is no significant similarity between the top 18 NCEs and active compounds ($T < 0.6$).

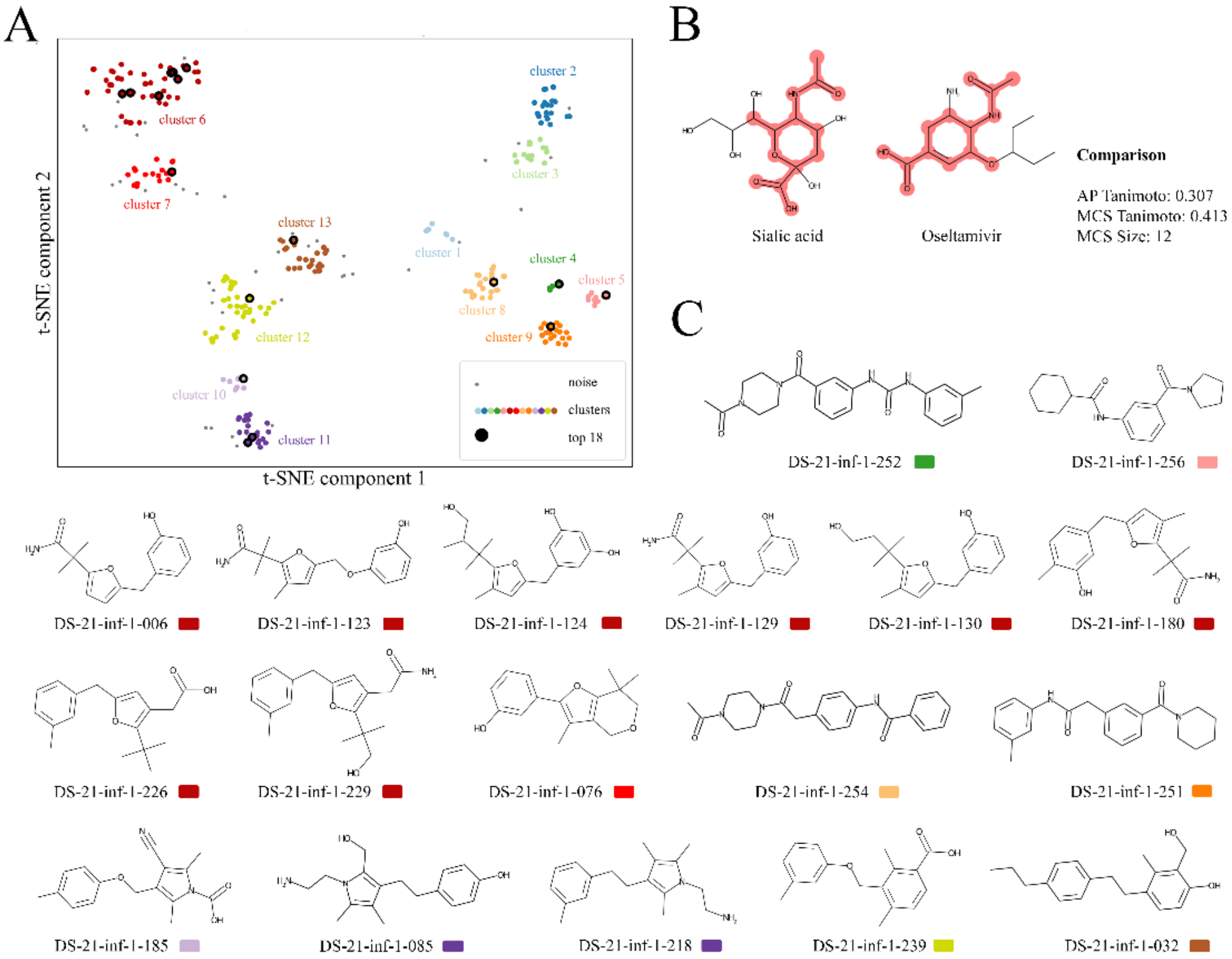

**Figure 4.** Chemical structures and diversity of the generated NCEs. (A) HDBSCAN clustering of NCEs. Top NCEs are highlighted in bold. (B) Structure comparison of oseltamivir and sialic acid. (C) The top 18 NCEs are grouped into 10 structural clusters. The colored square at the bottom of each NCE indicates the cluster to which it belongs.

Next, we analyzed the physicochemical properties of top NCEs by using the SwissADME web service and summarized the main properties in table 2. The NCEs DS-21-inf-1-251, DS-21-inf-1-252, and DS-21-inf-1-254 have higher molecular weights (MWs) than oseltamivir (312.4 g/mol). The topological polar surface area (TPSA) of generated NCEs falls into a limited range with only two NCEs (DS-21-inf-1-123 and DS-21-inf-1-252) above 80 $Å^2$. The lipophilicity is constant in the 2.0 to 4.0 range of predicted log P, except DS-21-inf-1-032 which shows the highest number (4.29) among analyzed NCEs. All NCEs have fewer rotatable bonds and H-bond acceptors than oseltamivir. DS-21-inf-1-085 and DS-21-inf-1-124 have more H-bond donors than other molecules including oseltamivir.

**Table 2.** Physicochemical properties of selected candidates and oseltamivir predicted by SwissADME web service.

| Name/ ID | SMILE | MW (g/mol) | TPSA ($Å^2$) | LogPo/w consensus | Number of rotatable bonds | Number of H-bond acceptors | Number of H-bond donors |
|---|---|---|---|---|---|---|---|
| **Oseltamivir** | CCC(CC)OC1C=C(CC(C1NC(=O)C)N)C(=O)OCC | 312.40 | 90.65 | 1.43 | 9 | 5 | 2 |
| **DS-21-inf-1-006** | CC(C)(C(N)=O)c1ccc(Cc2cccc(O)c2)o1 | 259.30 | 76.46 | 2.14 | 4 | 3 | 2 |
| **DS-21-inf-1-032** | CCCc1ccc(CCc2ccc(O)c(CO)c2C)cc1 | 284.39 | 40.46 | 4.29 | 6 | 2 | 2 |
| **DS-21-inf-1-076** | Cc1c(-c2cccc(O)c2)o | 258.31 | 42.60 | 3.17 | 1 | 3 | 1 |
| | c2c1COCC2(C)C | | | | | | |
| **DS-21-inf-1-085** | Cc1c(CCc2ccc(O)cc2)c(CO)n(CCN)c1C | 288.38 | 71.41 | 2.03 | 6 | 3 | 3 |
| **DS-21-inf-1-123** | Cc1cc(COc2cccc(O)c2)oc1C(C)(C)C(N)=O | 289.33 | 85.69 | 2.16 | 5 | 4 | 2 |
| **DS-21-inf-1-124** | Cc1cc(Cc2cc(O)cc(O)c2)oc1C(C)(C)C(C)CO | 304.38 | 73.83 | 3.17 | 5 | 4 | 3 |
| **DS-21-inf-1-129** | Cc1cc(Cc2cccc(O)c2)oc1C(C)(C)C(N)=O | 273.33 | 76.46 | 2.43 | 4 | 3 | 2 |
| **DS-21-inf-1-130** | Cc1cc(Cc2cccc(O)c2)oc1C(C)(C)CCO | 274.35 | 53.60 | 3.33 | 5 | 3 | 2 |
| **DS-21-inf-1-180** | Cc1ccc(Cc2cc(C)c(C(C)(C)C(N)=O)o2)cc1O | 287.35 | 76.46 | 2.82 | 4 | 3 | 2 |
| **DS-21-inf-1-185** | Cc1ccc(OCc2c(C#N)c(C)n(C(=O)O)c2C)cc1 | 284.31 | 75.25 | 2.61 | 4 | 4 | 1 |
| **DS-21-inf-1-218** | Cc1cccc(CCc2c(C)c(C)n(CCN)c2C)c1 | 270.41 | 30.95 | 3.57 | 5 | 1 | 1 |
| **DS-21-inf-1-226** | Cc1cccc(Cc2cc(CC(=O)O)c(C(C)(C)C)o2)c1 | 286.37 | 50.44 | 3.84 | 5 | 3 | 1 |
| **DS-21-inf-1-229** | Cc1cccc(Cc2cc(CC(N)=O)c(C(C)(C)CO)o2)c1 | 301.38 | 76.46 | 2.67 | 6 | 3 | 2 |
| **DS-21-inf-1-239** | Cc1cccc(OCc2c(C)ccc(C(=O)O)c2C)c1 | 270.32 | 46.53 | 3.64 | 4 | 3 | 1 |
| **DS-21-inf-1-251** | Cc1cccc(NC(=O)Cc2cccc(C(=O)N3CCCCC3)c2)c1 | 336.43 | 49.41 | 3.38 | 6 | 2 | 1 |
| **DS-21-inf-1-252** | CC(=O)N1CCN(C(=O)c2cccc(NC(=O)Nc3cccc(C)c3)c2)CC1 | 380.44 | 81.75 | 2.04 | 7 | 3 | 2 |
| **DS-21-inf-1-254** | CC(=O)N1CCN(C(=O)Cc2ccc(NC(=O) | 365.43 | 69.72 | 1.96 | 7 | 3 | 1 |
| | c3ccccc3)cc2)CC1 | | | | | | |
| **DS-21-inf-1-256** | O=C(Nc1cccc(C(=O)N2CCCC2)c1)C1CCCCC1 | 300.40 | 49.41 | 2.95 | 5 | 2 | 1 |

### *2.5 MD simulations analysis*

We conducted MD simulations to reveal the stability and interaction energy between top NCEs and NAs. The MD experiments were carried out for the native and H275Y mutant NAs. For the initial orientation for MD, we took the orientations obtained by docking. Based on the obtained MD trajectories, a distance analysis was carried out to study the stability of NCEs in the NAs binding pocket throughout the entire MD time (100 ns). As a result of distance analysis, it was found that only 8 NCEs, DS-21-inf-1-076, DS-21-inf-1-085, DS-21-inf-1-124, DS-21-inf-1-185, DS-21-inf-1-218, DS-21-inf-1-226, DS-21-inf-1-239, DS-21-inf-1-254, as well as oseltamivir, were able to form a stable interaction with the binding pocket of native and mutant NAs. These NCEs remained in the binding pocket throughout the entire MD simulation. For DS-21-inf-1-129, DS-21-inf-1-130, DS-21-inf-1-229, and DS-21-inf-1-256, a stable interaction was observed only with the native NA. In contrast, DS-21-inf-1-032, DS-21-inf-1-251 and DS-21-inf-1-252 form a stable interaction with the mutant NA. Finally, no stable interaction was seen between DS-21-inf-1-006, DS-21-inf-1-123, DS-21-inf-1-180 and NAs. Further analyses were carried out for MD trajectories of oseltamivir and 8 NCEs that showed a stable interaction in the binding pocket of both native and H275Y mutant NAs. To study the stability of the conformations of oseltamivir, NCEs and NAs during the MD simulation, we analyzed the Root Mean Square Deviations (RMSD). The calculation results are shown in figure 5.

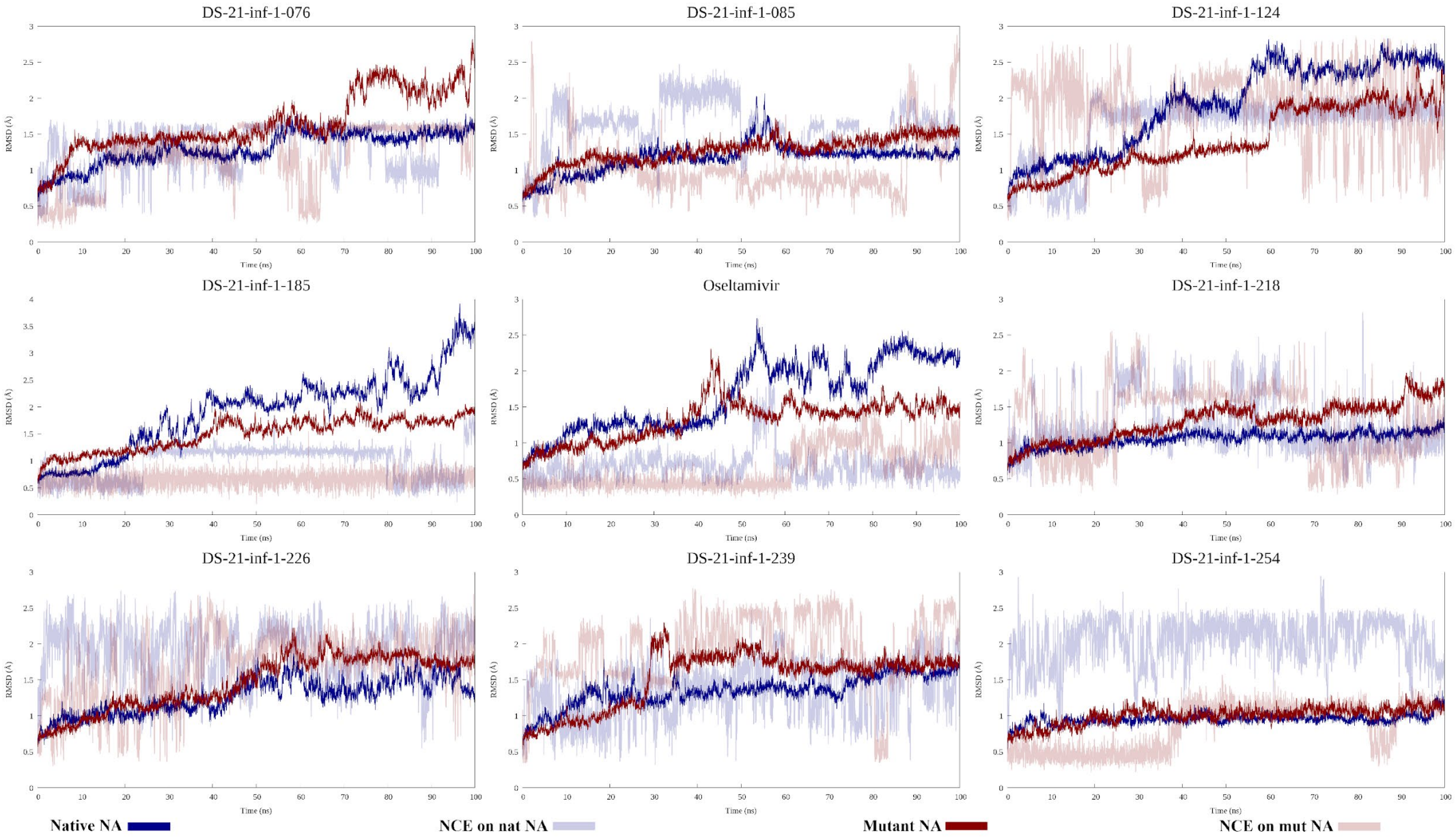

**Figure 5.** Root Mean Square Deviations correspond to NCEs and NAs during MD simulation (100ns).

The analysis results showed that the average value of RMSD for oseltamivir in the active site of native NA was 0.68 Å, whereas NCEs varied from 0.96 to 2 Å. In the case of interaction with the H275Y mutant NA, the average values of RMSD for oseltamivir and NCEs were 0.63 Å and 0.66-1.9 Å, respectively. The average RMSD for native NAs interacting with oseltamivir was equal to 1.66 Å. For NCEs, it varied from 0.95 to 1.9 Å. In the case of H275Y mutant NA, it was 1.3 Å for oseltamivir and 1-1.65 Å for NCEs (figure 5).

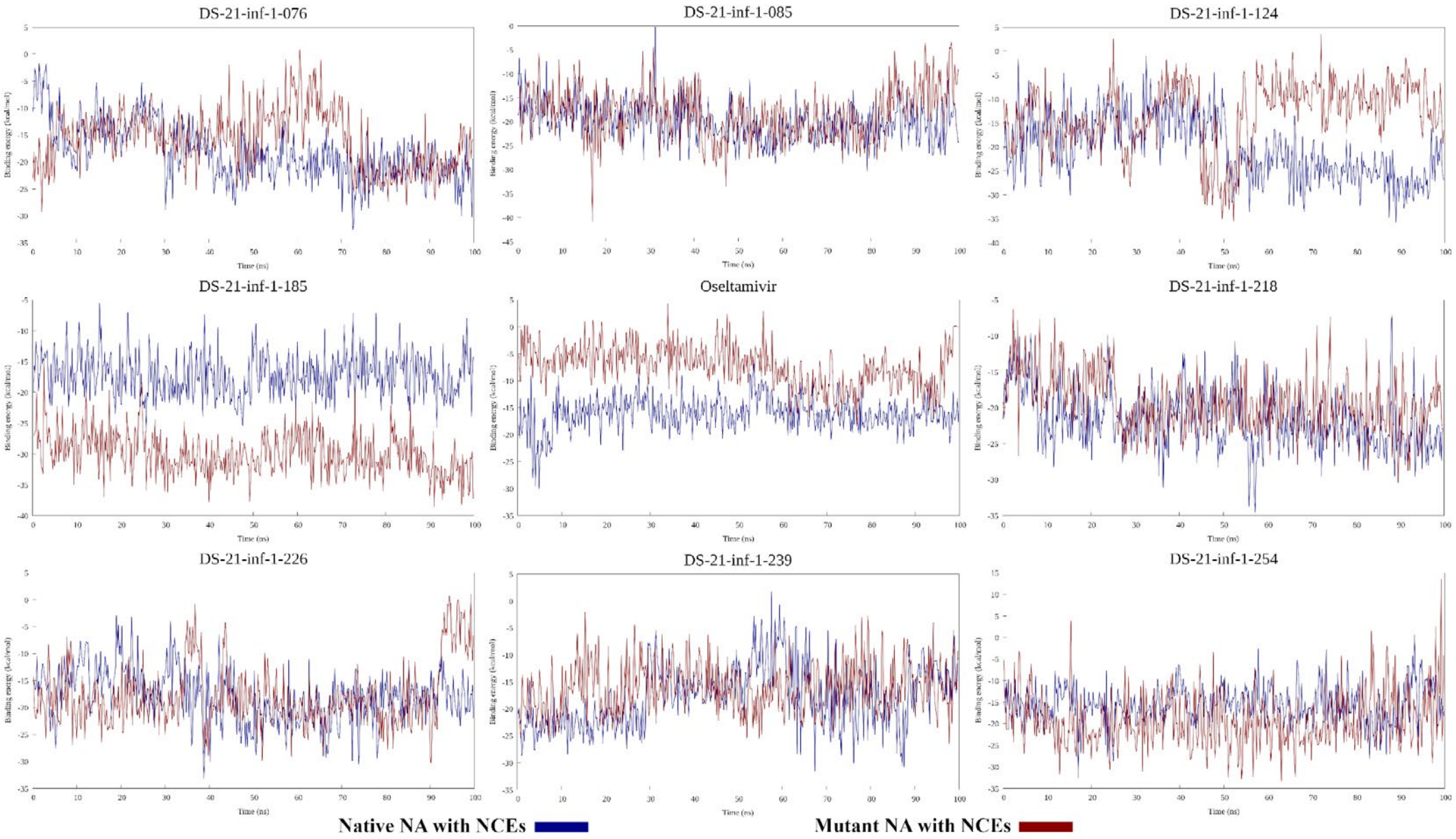

**Figure 6.** Interaction energy as a function of time. The total interaction energy of oseltamivir and NCEs with NAs are presented as a function of time.

As a result of MD of oseltamivir interaction with NAs, the average interaction energy with native and mutant NAs was -10.06 kcal/mol and -7.45 kcal/mol, respectively. As shown in figure 6, there was an oscillation of the interaction energy between oseltamivir and NAs, indicating that the interaction of the oseltamivir and NAs proceeded in the stationary mode. Free energy decomposition analysis for frames with the lowest interaction energy values (-30.04 and -18.5 kcal/mol for native and mutant NAs, respectively) during the entire MD showed that oseltamivir interacted with the following hot spots residues: GLU119, ARG152, TRP179, ILE223, GLU228, ASP244, GLU277, GLU278, ARG293, ARG368, TYR402, GLU425 in case of both NAs; LYS150, THR226, ASP244, TYR402 in case of native NA; ASP151 in case of mutant NA (figure 7 and figure 8). The interaction between DS-21-inf-1-076 and NAs proceeded in the stable mode (figure 6). The average interaction energy with native and mutant NAs was -18.08 kcal/mol and -15.94 kcal/mol, respectively. For the frames with the lowest interaction energy values (-32.67 and -29.28 kcal/mol), DS-21-inf-1-076 interacted with ARG368, TRP399, ILE427, PRO431 for both NAs; THR148, ILE149, GLU425 for native NA; SER367, ARG428, GLY429, ARG430, LYS432 for mutant NA (figure 7 and figure 8). The average interaction energy of DS-21-inf-1-085 with native and mutant NAs was -20.03 kcal/mol and -18.31 kcal/mol, respectively. The interaction of the DS-21-inf-1-085 and NAs proceeded in the stationary mode (figure 6). For the frames with the lowest interaction energy values (-30.34 and -40.85 kcal/mol), the interaction arose with the following hot spot residues: SER367, ARG368, TRP399, ILE,427, GLY429, ARG430, PRO431, LYS432 in case of both NA; ARG118, ILE149, GLU433 in case of native NA; ASP324, ASN325, PRO326, ALA343, ASN344, SER366, ARG428 in case of mutant NA (figure 7 and figure 8). DS-21-inf-1-124 - NAs interaction proceeded in the stable mode (figure 6) with the average interaction energy of -20.27 kcal/mol and -13.18 kcal/mol with native and mutant NAs, respectively. For native NA, the following hot spot residues were identified: ARG152, GLU119, ASP151, LYS150, ARG156, TRP179, LEU134, ARG118, and ILE223. For mutant NA, ARG368, ASN325, LYS432, SER367, TRP 399, PRO326, ILE427, PRO431, VAL 346, ALA343, SER366, and ASP324 were identified as hot spot residues (figure 7 and figure 8). DS-21-inf-1-185 - NAs complex formation proceeded in the stable mode (figure 6). While interaction with native NA occurred with the average energy of -17.19 kcal/mol, this NCE demonstrated the best binding free energy with mutant NA (-29.97 kcal/mol). For the frames with the lowest interaction energy values (-26.59 and -38.54 kcal/mol), interaction occurred with the following hot spots: ARG368, TRP399, ILE427, GLY429, ARG430, PRO431, LYS432 in the case of both NA; ILE149, SER367, GLU425 in the case of native NA; ASN325, PRO326, ALA343, ASN344, ARG428 in the case of mutant NA (figure 7 and figure 8). Among all NCEs, DS-21-inf-1-218 displayed the best binding energy with native NA (-21.71 kcal/mol), whereas the average interaction energy with mutant NA was -19.27 kcal/mol. The interaction with both NAs proceeded in the stable mode (figure 6). For both NAs, the following hot spot residues were identified: ARG118, ARG368, TRP399, ILE427, ARG428, ARG430, PRO431, and LYS432. In addition, ILE149, TYR402, and THR438 residues were determined for native NA. For mutant NA, ASN325,

SER367, GLY429, and GLU433 were predicted to have a major contribution to the DS-21-inf-1-218 -NA complex formation (figure 7 and figure 8). Interaction of DS-21-inf-1-226 with native and mutant NAs proceeded in the stable mode with the average energies of -17.92 kcal/mol and -17.87 kcal/mol, respectively (figure 6). For the frames with the lowest interaction energy values (-33.21 and -30.32 kcal/mol), interaction occurred with the following residues: ARG368, TRP399, ILE427, and PRO431 for both NAs; ARG118, GLU119, THR148, ILE149, and LYS150 for native NA; SER367, ASN369, ARG428, GLY429, ARG430, and LYS432 for mutant NA (figure 7 and figure 8).

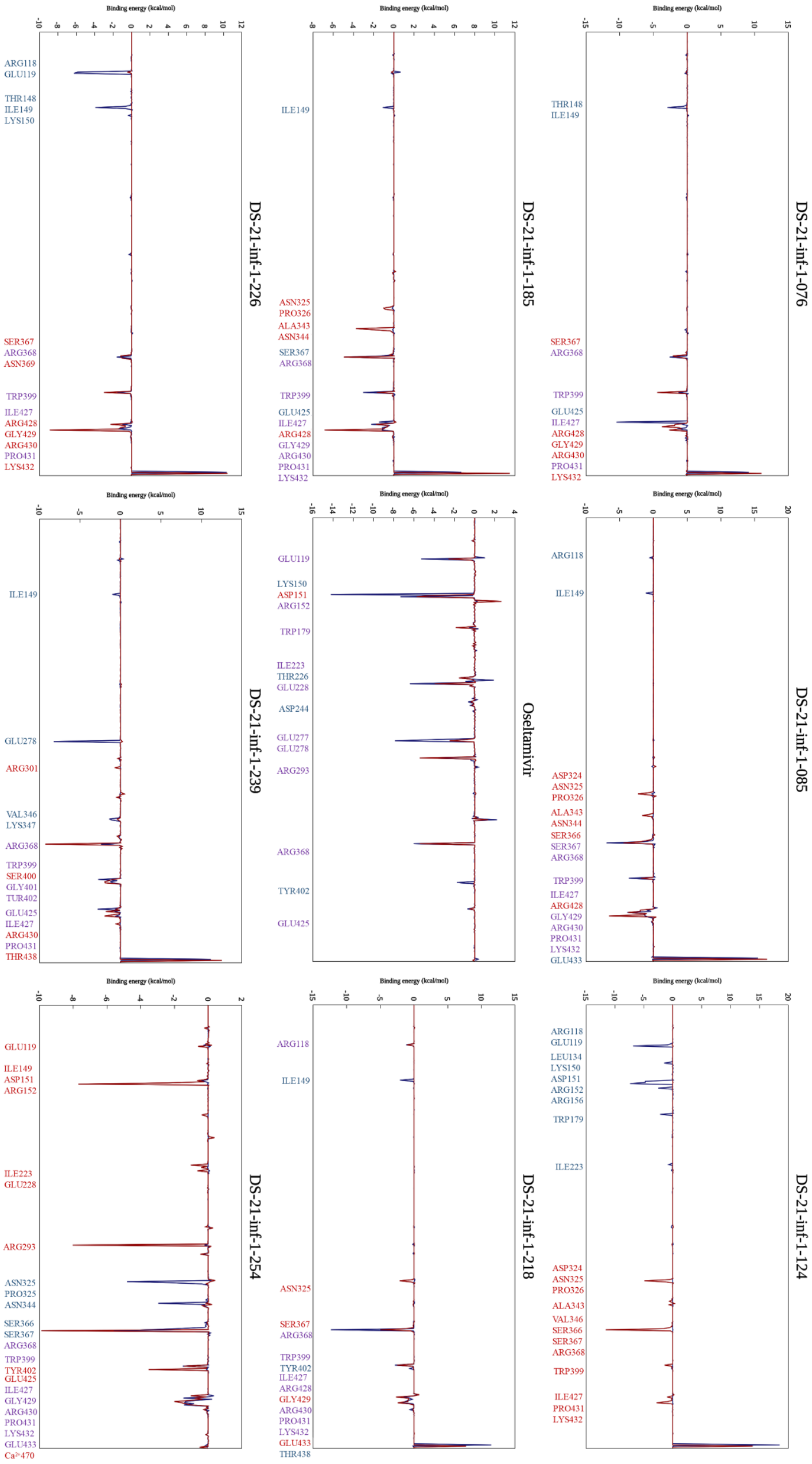

**Figure 7.** Energy decomposition of individual residues from MM/PBSA contributing to the total binding free energy of NAs with oseltamivir and NCEs. Residues contributing to the interaction energy in the case of the native NA are shown in red, in the case of the mutant NA in blue, and in both cases in purple.

DS-21-inf-1-239 bound to native and mutant NAs with the average interaction energy of -17.67 kcal/mol and -16.15 kcal/mol, respectively. The interaction of the DS-21-inf-1-239 and NAs proceeded in the stable mode (figure 6). For the frames with the lowest interaction energy values (-31.6 and -26.52 kcal/mol), interaction occurred with the following hot spots residues: ARG368, TRP399, GLY401, TYR402, GLU425, ILE427, and PRO431 for both NAs; ILE149, GLU278, VAL346, and LYS347 for native NA; ARG301, SER400, ARG430, and THR438 for mutant NA (figure 7 and 8).

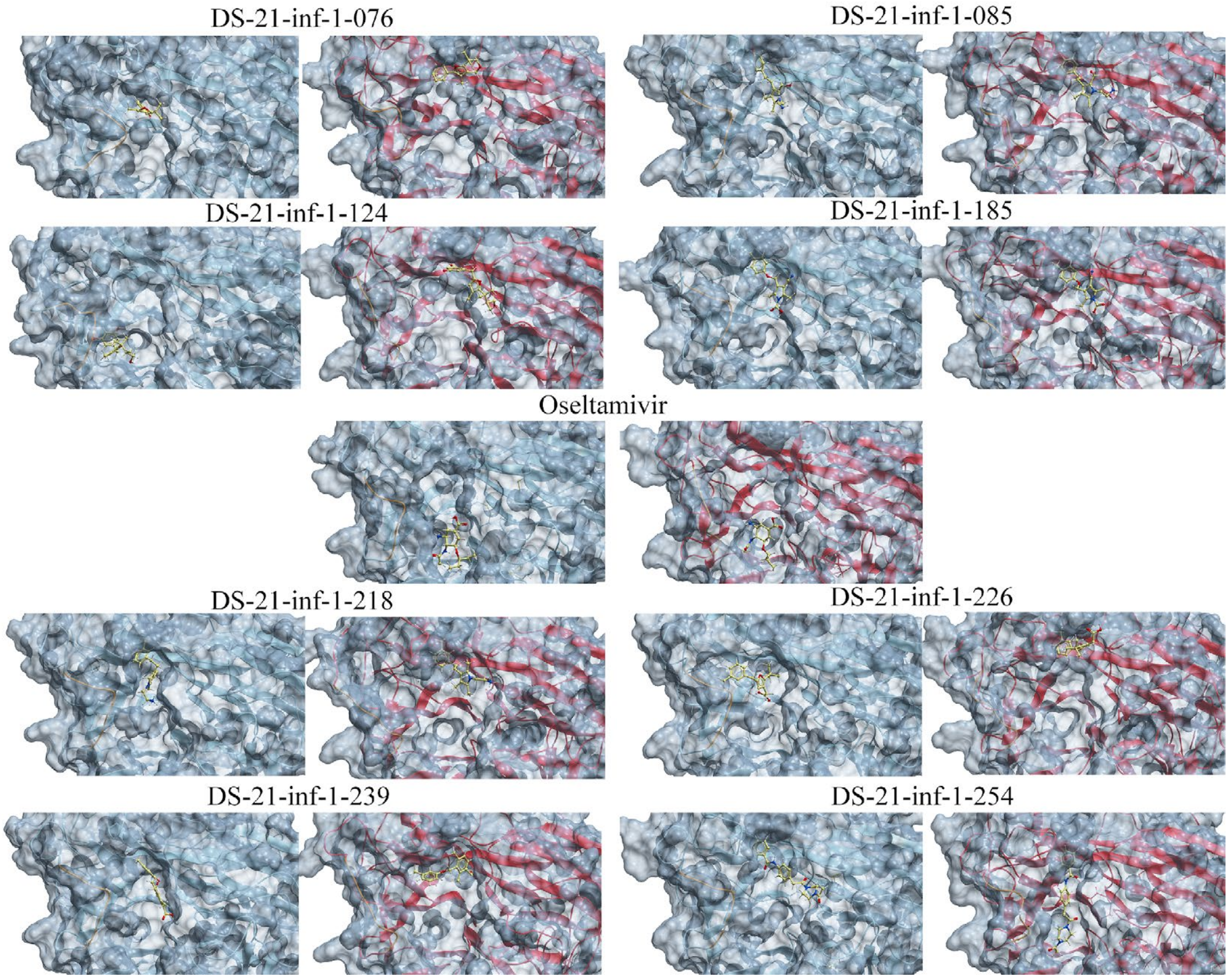

**Figure 8.** Comparison of the NAs active sites in the presence of oseltamivir and NCEs. NAs structures are shown in surface representation with the protein main chain shown in light blue for native NA and red for mutant. The 150-loop is shown in orange. The structures of oseltamivir and NCEs are colored by atom types.

Finally, DS-21-inf-1-254 interacted with NAs in the stable mode with the average energies of -15.59 kcal/mol (native NA) and -19.12 kcal/mol (mutant NA) (figure 6). For the frames with the lowest interaction energy values (-32.59 and -33.25 kcal/mol), ARG368, TRP399, ILE427, ARG430, PRO431, LYS432, GLU433, and GLY429 were determined as hot spots residues in both NAs; ASN325, PRO326, ASN344, SER366, and SER367 in native NA; GLU119, ILE149, ASP151, ARG152, ILE223, GLU228, ARG293, TYR402, GLU425, and CA470 in mutant NA (figure 7 and figure 8).

### *2.6 Interaction of selected NCEs with group 2 and influenza B virus NAs*

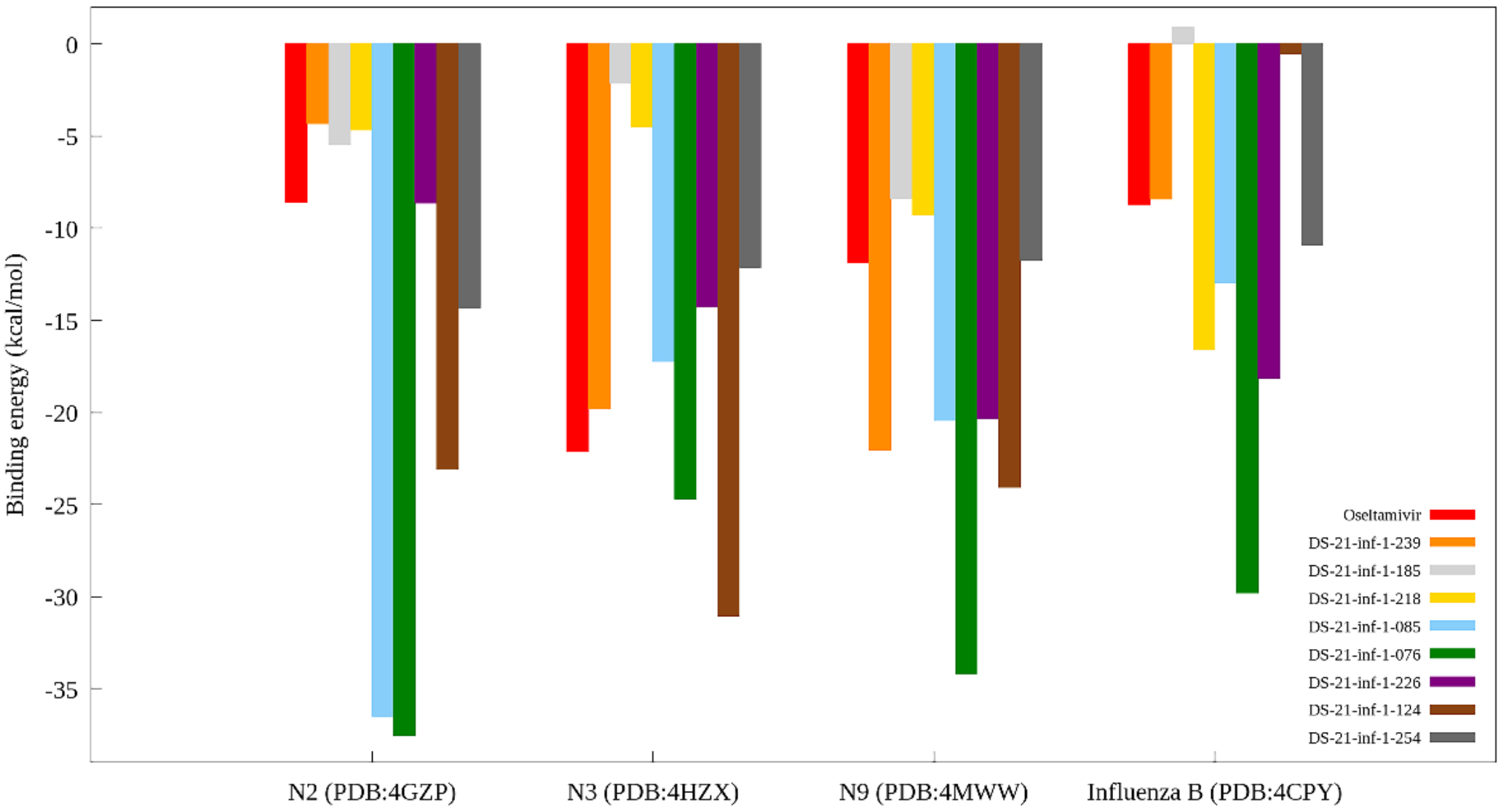

**Figure 9.** Interaction energies between selected NCEs and group 2 and influenza B virus NAs. The binding free energies were calculated by MM/PBSA method.

Since NCEs have been generated to target the NAs of influenza A virus subtype H1N1 which belongs to the group 1 NAs, we conducted additional in silico experiments to explore whether selected NCEs have binding affinity to the group 2 (N2, N3 and N9) and influenza B virus NAs. As shown in figure 9, DS-21-inf-1-076 (-37.56 kcal/mol), DS-21-inf-1-085 (-36.51 kcal/mol), DS-21-inf-1-124 (-23.11 kcal/mol) and DS-21-inf-1-254 (-14.32 kcal/mol) have significantly better binding affinity to the N2 than oseltamivir (-8.57 kcal/mol). For N3, only DS-21-inf-1-076 (-24.68 kcal/mol) and DS-21-inf-1-124 (-31.08 kcal/mol) have higher binding free energy than oseltamivir (-22.13 kcal/mol). Interestingly, oseltamivir exerted significantly higher binding affinity to N3 than to other NAs. This result is in agreement with *in vitro* experiments, demonstrating that oseltamivir is able to inhibit N3 with a lower $IC_{50}$ than N1 [28]. For N9 and influenza B virus NA, DS-21-inf-1-076 displayed the highest binding affinity among tested structures, whereas DS-21-inf-1-185 has the worst binding free energy.

## 3. Discussion

Due to the fact that influenza viruses vary continuously because of antigenic drifts and shifts, the applicability of vaccines as prophylaxis is limited. Therefore, effective treatment measures are always needed to reduce the disease burden caused by influenza viruses. For many years, NA inhibitors oseltamivir, zanamivir, peramivir, and laninamivir, as well as the adamantane derivatives amantadine and rimantadine have been the only licensed drugs for the treatment of influenza viruses. However, since the 2004-2005 influenza season, the use of adamantane derivatives has been no longer recommended because of the emergence of resistance in circulating influenza virus strains [29]. Resistance to other drugs was also reported. The first oseltamivir-resistant influenza A virus emerged in the 2007-2008 influenza season. During the next season, the oseltamivir-resistant influenza A virus became dominant in some countries such as France, Germany, and Japan [30]. Today, resistance to oseltamivir is reported mostly in immunocompromised patients [31,32].

The main mutation responsible for the oseltamivir resistance is H275Y; a histidine to tyrosine substitution at the position of 275 of influenza A N1 neuraminidase [33]. However, this mutation does not reduce the susceptibility of the influenza A virus to zanamivir [34]. Furthermore, several independent teams reported about oseltamivir analogs exhibited better therapeutic activity against H275Y mutant strains than oseltamivir [35-37], suggesting that it is possible to develop new antiviral candidates that can successfully inhibit native and H275Y mutant neuraminidases. Machine learning (ML) approaches have had a transformative effect on pharmaceutical research and development over the last decade due to improvements in ML algorithms and significant increases in computational power [38,39]. Today, almost all stages of drug discovery, including target identification and small molecule design can be advanced by utilizing ML algorithms and ML-based software [40]. Different ML strategies such as Generative Adversarial Networks, Autoencoders, and deep RL are available for designing new molecules with optimal pharmacokinetic properties, bioactivity, solubility, etc. For instance, Zhavoronkov et al. [41] developed an RL-based deep generative model and used it to discover potent inhibitors of discoidin domain receptor 1. Recently, Bung et al. [42] utilized Transfer Learning and RL to design small molecules capable of binding to the 3CL protease of SARS-CoV-2. In contrast with supervised learning methods, RL has more flexible learning objectives (reward function) and does not depend on the existence of viable labeled datasets. Thus, RL is more preferential for working with targets that have little or no empirical data. In this work, we employed the RL algorithm for the de novo design of NCEs capable of binding to the native and H275Y mutant NAs of influenza A virus subtype H1N1. The set of 66211 NCEs generated after three independent experiments was subjected to prioritization by filtering rules, synthetic accessibility, and structural alerts. After prioritization, 18 NCEs with better MM/PBSA scores than oseltamivir were further analyzed by molecular dynamics simulations. Results obtained from the deep analysis suggest that 8 NCEs, DS-21-inf-1-076, DS-21-inf-1-085, DS-21-inf-1-124, DS-21-inf-1-185, DS-21-inf-1-218, DS-21-inf-1-226, DS-21-inf-1-239, DS-21-inf-1-254 form stable complexes with the binding pocket of both native and mutant NAs of influenza A H1N1 throughout the entire simulation period. Per-residue energy decomposition studies revealed that all NCEs (except DS-21-inf-1-124) and oseltamivir had high interaction energy with ARG368, which is an essential amino acid residue for the interaction of oseltamivir and other NA inhibitors [43,44]. Interestingly, all NCEs have non-sialic acid-like structures but showed a similar binding mode as oseltamivir, suggesting that it is possible to find new scaffolds with better binding and antiviral properties than sialic acid-like inhibitors [45]. According to the phylogenetic mapping of NAs from different influenza A viruses, there are two groups of NAs: group 1 contains N1, N4, N5, and N8, and group 2 contains N2, N3, N6, N7, and N9. The main difference between groups is a very flexible 150-loop that includes one of the main catalytic residues, aspartic acid 151. In group 1 NAs, the 150-loop opens up a large new pocket in the active site, whereas the group 2 NAs display no movement of this loop [46,47]. Although the active site residues in N1–N9 are highly conserved, we studied the binding affinity of selected NCEs with group 2 NAs to determine whether they may act as pan-influenza A virus inhibitors. Furthermore, given the fact that the structural homology between NAs of influenza A and B viruses is about 30% and some NA inhibitors have lower efficiency against influenza B than influenza A virus [48,49], we also studied the binding affinity of NCEs with the NA of influenza B virus. Our results demonstrated that most NCEs have much better MM/PBSA binding free energy against group 2 and influenza B virus NAs than oseltamivir, suggesting that these NCEs could be considered as antiviral candidates acting on both influenza A and B viruses. In conclusion, we leveraged a deep RL algorithm to design potential NCEs with desired properties. The results showed that our generative algorithm can generate synthesizable NCEs with low or no similarity to existing NA inhibitors while being able to bind better to native and mutant NAs than oseltamivir. Our RL-based drug discovery pipeline can be successfully implemented at scale to create target-specific small or large libraries consisting of novel NCEs with optimized features.

## 4. Materials and Methods

### *4.1 Reinforcement learning*

The cornerstone of RL methodology is the agent whose goal is to learn the optimal policy through trial-and-error search, thereby maximizing the reward function. For this study, RL can be described as a Markov decision process (MDP) with the following components: 1) State (St) - Small molecule that is represented by a graph; 2) Action space (A(St)) - list of possible modifications to the current state. Each state has a variable number of actions that depend on the molecule’s structure. We dropped St from action space notation and denoted it as A to make it more readable; 3) Actions (At) - action picked by the agent from the action space A that will result in a new state deterministically; 4) Reward (Rt+1) - numerical value received by the agent from reward function after picking action; 5) New State (St+1) - next small molecule represented by a graph after picking a specific action. In this study, the agent started from the initial scaffold molecule (S0) which was the benzene ring. Then, it selected action from the available action space At ∈ A and received Rt+1 and St+1 from the environment at each step (0,1,2, ... N). Considering that drug-like space spans from $10^{60}$ to $10^{120}$ [50], the agent should be able to quickly switch between chemical scaffolds and optimize on an atomic level, as even small changes to the molecular structure can result in significant changes in the physicochemical properties. Possible modifications (action space) at each timestep were defined as a concatenation of atom-based actions from MolDQN and fragment-based actions from CReM [51,52]. Atom-based actions were progressing by making small modifications to existing molecules by changing the individual atoms, adding and deleting existing bonds. Fragment-based actions were complementary to atom-based actions in the way that they added or removed whole fragments in the molecule at each step. By combining atom- and fragment-based methods, the agent learned to utilize both methods in a complementary way to explore the chemical space more efficiently.

### *4.2 Q-Learning modifications*

We used the following modifications on top of DQN: 1) GNN as Policy Network - we utilized molecular graphs as an input and Attentive FP [53] as our policy network. The Featurization of molecular graphs was carried out similarly to Attentive FP; 2) Double Q Learning - to reduce overoptimism of Q values, we used Double Q Learning [54]. This technique decouples action selection and estimation from each other and as a result reduces the Q value overestimation bias; 3) Polyak update - we used polyak averaging for updating the target network. It has been shown that polyak update stabilizes the learning process for actor-critic networks compared to simply copying policy network weights to the target network with some periodicity [55]; 4) Bootstrapped Q Learning – we adapted Bootstrapped Q Learning from Osband et al. [56]. They have shown that Bootstrapped DQN agent learns more efficiently compared to DQN; 5) Decaying epsilon - to encourage more exploration at the beginning of the training, we used decaying epsilon overtime; 6) Change of starting molecule - to encourage the agent to explore more chemical space, all generated NCEs were stored. Then, one of the NCEs from the top 5% percentile ranked by reward was randomly selected as a new starting point. The starting molecule was changed every 100 episodes; 7) Prioritized Experience Replay - we implemented a Prioritized Experience Replay buffer, which is shown to increase the learning of agent to achieve better performance over uniform Double DQN [57]; 8) Maximum Q Reward - the majority of the existing RL methods either optimize the expected cumulative return or the reward at the end of the episode. In the context of molecular property optimization, optimizing maximum reward along the trajectory instead of maximizing the expected cumulative return is more fitting for the task of discovering molecules with good properties. Thus, we adapted the maximum reward formulation version from Gottipati et al. [58].

### *4.3 Reward shaping*

A reward was developed on the basis of binding free energy, SA score, and QED. The reward is defined as

$$\text{Reward} = \text{normalizedSA} \times \text{QED} \times -1 \times (\text{BindingEnergy}_{\text{native}} + \text{BindingEnergy}_{\text{mutant}})$$

To estimate the synthesizability of NCEs, we used a normalized version of SA Score [23].

$$\text{normalizedSA} = 1-(\text{SA}-1)/9$$

For drug-likeness, we used QED, which is a drug-likeness score based on the physicochemical properties of oral drugs [59]. Binding free energy was calculated by using Autodock Vina [60]. As binding energy from Autodock Vina has a negative sign, while the objective of the RL algorithm is to maximize the reward, we multiplied the binding energy by -1. Both QED and SA scores varied between 0 and 1, while binding energy was potentially unlimited.

### *4.4 Molecular Docking*

AutoDock Tools was used for the estimation of the grid box (< 27 Å), calculation of the NAs and NCEs charges and the addition of the polar hydrogens [61]. Molecular docking was performed using AutoDock Vina software with “exhaustiveness” set to 16. AutoDock Vina uses “Iterated Local Search global optimizer” and Broyden-Fletcher-Goldfarb-Shanno (BFGS), which is a quasi-Newton method for the local optimization, generation of docking poses and hybrid scoring function (empirical + knowledge-based) [60]. Standard parameters recommended by the developers were used for the molecular docking procedure.

### *4.5 Rescoring of molecular docking results*

The molecular docking results were rescored using the iPBSA algorithm [62], which is based on the freely available AmberTools package [63]. It uses minimization and MM/PB(GB)SA methods to rescore binding affinities of complexes obtained by molecular docking. For rescoring, standard parameters were used recommended by the developer (https://github.com/sahakyanhk/iPBSA). The selection of the best ligands for further MD simulations was based on the binding free energy scores calculated by the MM/PBSA method.

### *4.6 Molecular Dynamics Simulations*

The MD simulations were carried out using the AMBER20 software package with the ff14SB force field for NAs parametrization [63,64]. NCEs were parameterized using an ANTECHAMBER package with the GAFF force field [65] and AM1-BCC charge model [66]. The complexes of NAs with bounded NCEs were solvated in the TIP3P water model and $Na^+/Cl^-$ ions at 150 mM concentration. The Monte Carlo barostat with reference pressure at 1 bar and Langevin thermostat with collision frequency 2 $ps^{-1}$ were used to keep the temperature at 309.75 K. The PME method with electrostatic interactions cutoff at 10 Å was used for the long-range interactions. Hydrogen bonds were constrained using the SHAKE algorithm with 2 fs integration step. Each simulation consisted of 10 ns of system equilibration and 100 ns of conventional MD with 2 fs simulation time step. For every MD using the CPPTRAJ program from the AmberTools, distance and RMSD analyses were carried out. A distance analysis was carried out based on calculating the distance between the center of mass of NAs backbone atoms surrounding the NCEs within a radius of 10 Å in the first frame of the trajectory and the center of mass of the NCEs throughout the entire MD. For NAs based on backbone atoms for least-squares fitting was calculated RMSD of backbone atoms throughout the entire MD. RMSD analysis for NCEs was carried out based on NCEs center of mass without fitting. Finally, for every MD, binding free energies were calculated by the MM/PBSA methods and MMPBSA.py program from the AmberTools package, using 500 frames with equal intervals collected from the entire MD and with ionic strength set to 0.150 mM. The frame with the lowest interaction energy value was extracted from every MD trajectory to decompose energies on a pairwise basis which was also carried out with the help of the MMPBSA.py program. Visualization and comparative analysis of the NAs tertiary structures and their complexes with oseltamivir and NCEs were performed using the ICM-Pro 3.9-2 program package [67]. The charts and bars were constructed and visualized using the Gnuplot 5.2 program.

### *4.7 Prediction of retrosynthetic reaction pathways*

The retrosynthesis of NCEs was done by Spaya and IBM RXN retrosynthesis tools and evaluated by in-house chemists. In retrosynthesis schemes, the steps of protection and de-protection of different functional groups were not included. Retrosynthetic analysis was done from commercially available products. PubChem CIDs and/or eMolecules identifiers of each starting compound can be found in retrosynthetic schemes.

**Supplementary Materials: Supporting Figures S1–S6 and Table S1 are included at the end of this manuscript; full retrosynthesis reaction pathways and the published version of record are available at https://doi.org/10.1080/07391102.2022.2158936.**

**Author Contributions:** Conceptualization, M.M, V.H. and H.Z.; methodology, M.M., N.A., G.A.; software, V.S.; investigation, N.A., H.Kh., I.T., Y.G., S.G., V.A., G.A.; writing—original draft preparation, M.M., V.H. and H.Z.; writing—review and editing, M.M. and H.Z.; supervision, H.Z. All authors have read and agreed to the published version of the manuscript.

**Funding:** This research received no external funding.

**Acknowledgments:** V.A. and G.A. are extending their sincere appreciation to Prof. Ruben Abagyan from Molsoft LLC (USA) for the opportunity to use ICM-PRO.

**Conflicts of Interest:** The authors declare no conflict of interest.

# Supplementary Materials

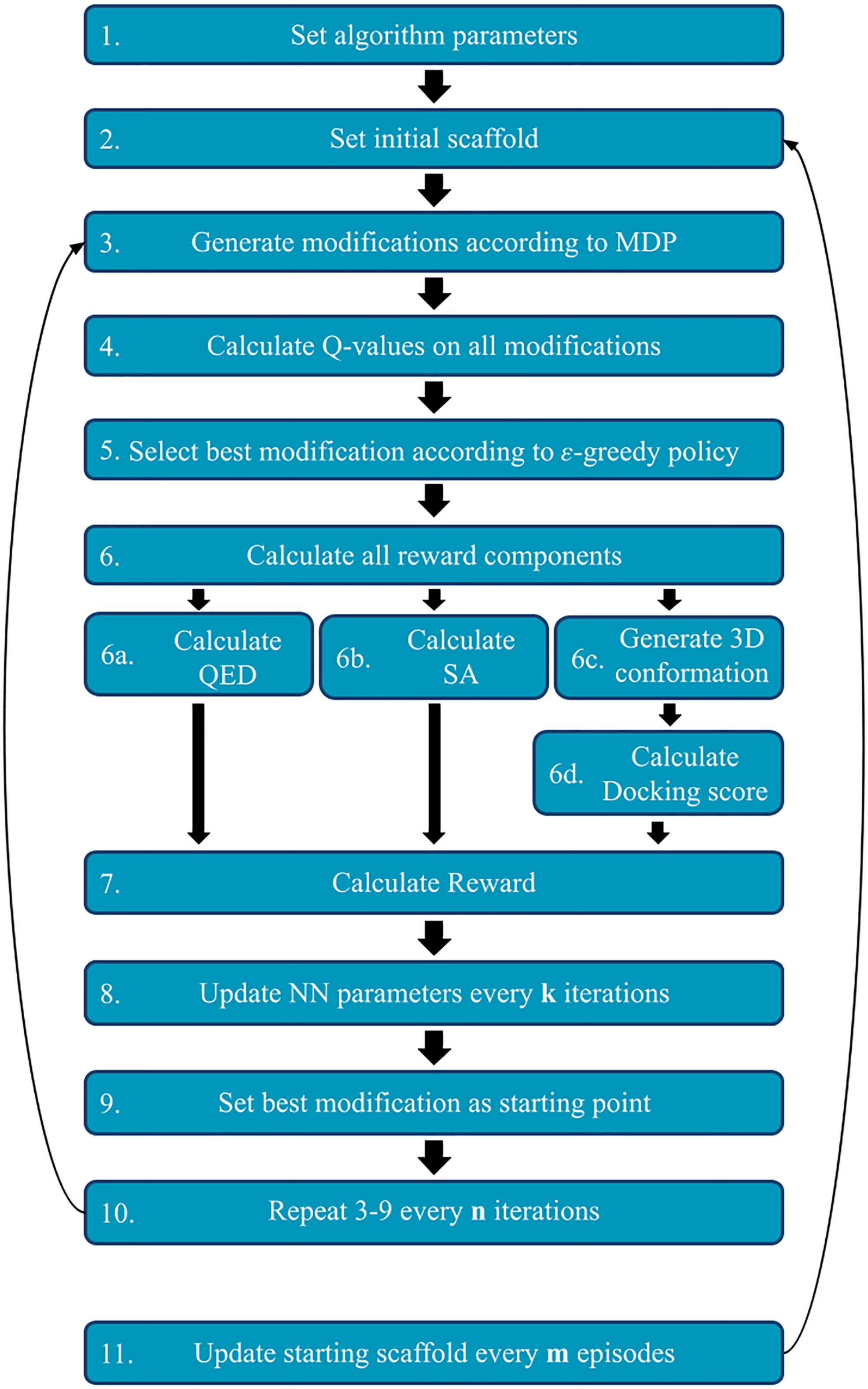

Figure S1. Schematic overview of the deep reinforcement learning (DRL) molecular generation algorithm.

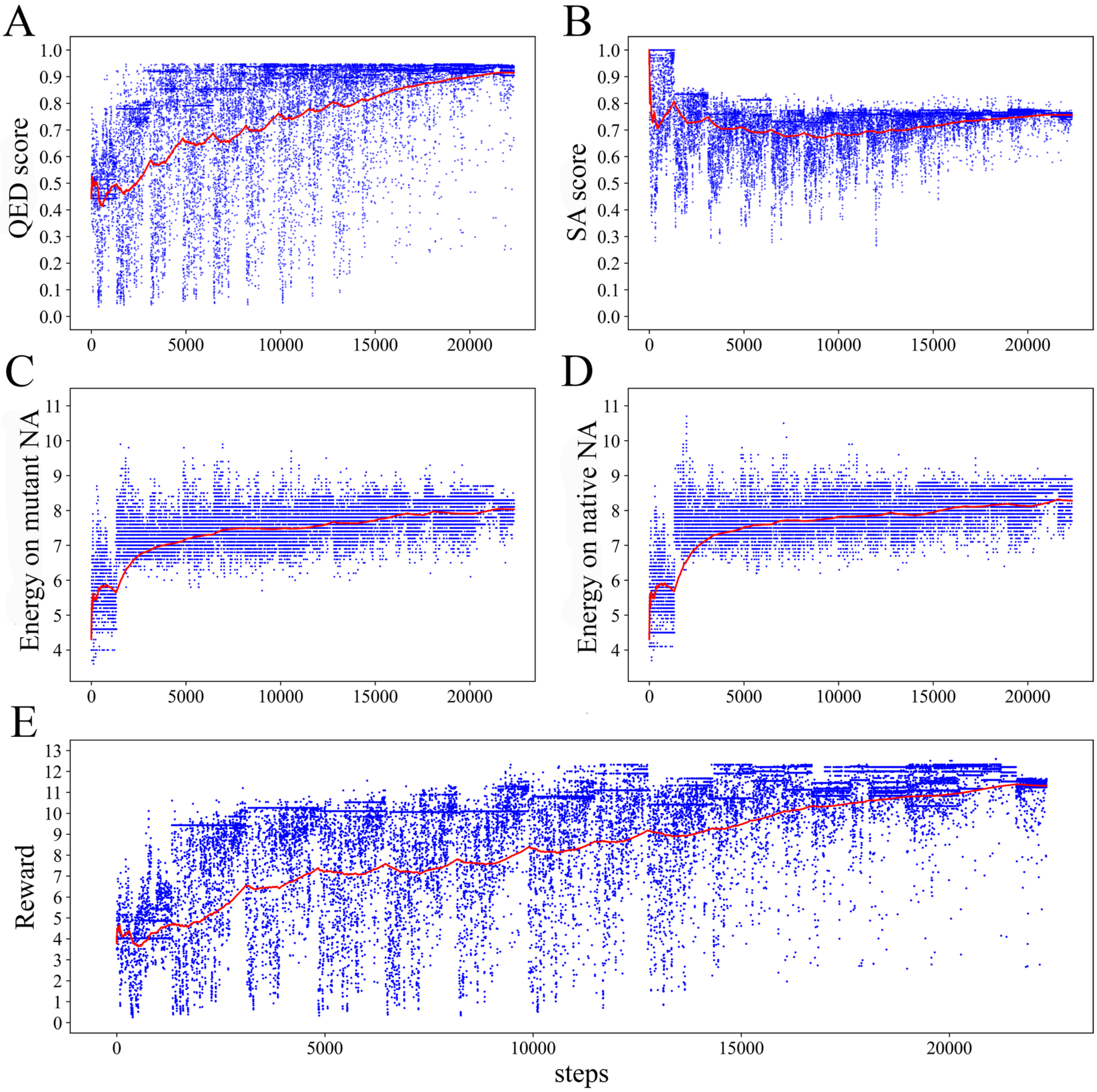

Figure S2. Learning dynamics of the RL algorithm in independent experiment 2. Changes in QED score (A), SA score (B), docking energies on mutant (C) and native (D) NAs, and reward score (E) are shown across training steps; the red line indicates the exponential moving average.

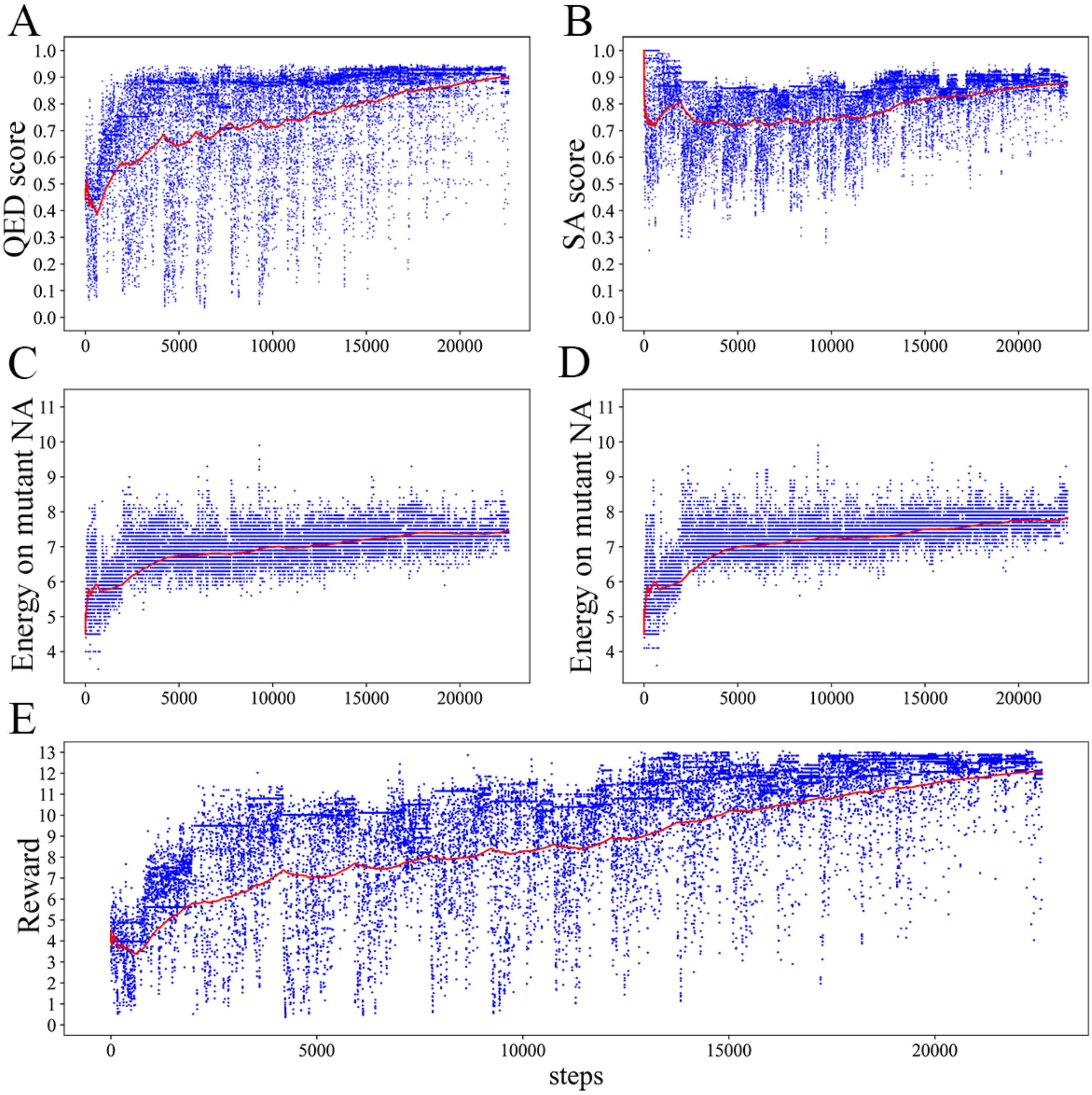

Figure S3. Learning dynamics of the RL algorithm in independent experiment 3. Changes in QED score (A), SA score (B), docking energies on mutant (C) and native (D) NAs, and reward score (E) are shown across training steps; the red line indicates the exponential moving average.

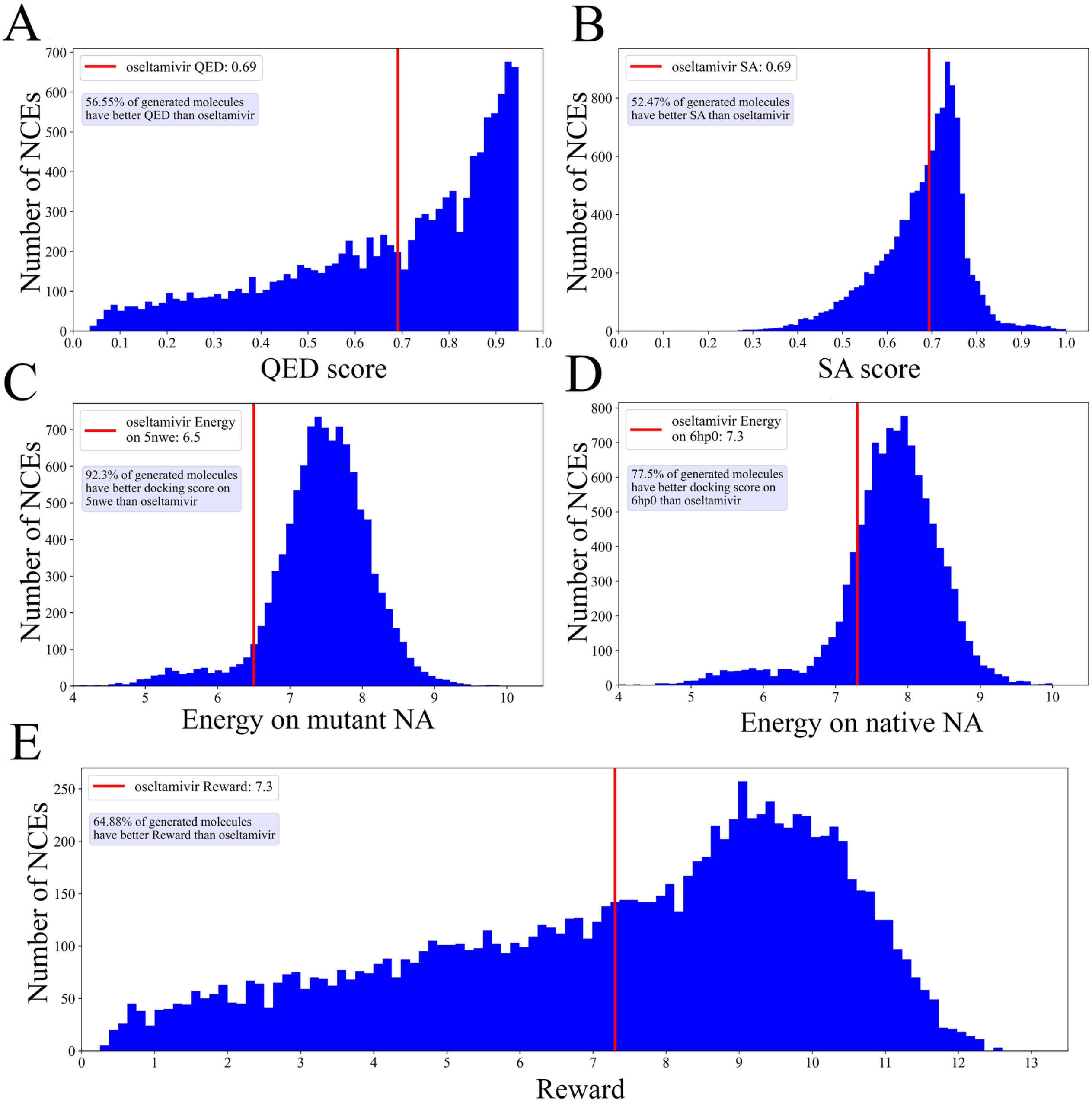

Figure S4. Score distributions of generated NCEs in independent experiment 2. Histograms of QED score (A), SA score (B), docking energies on mutant (C) and native (D) NAs, and reward score (E) relative to oseltamivir (red vertical line).

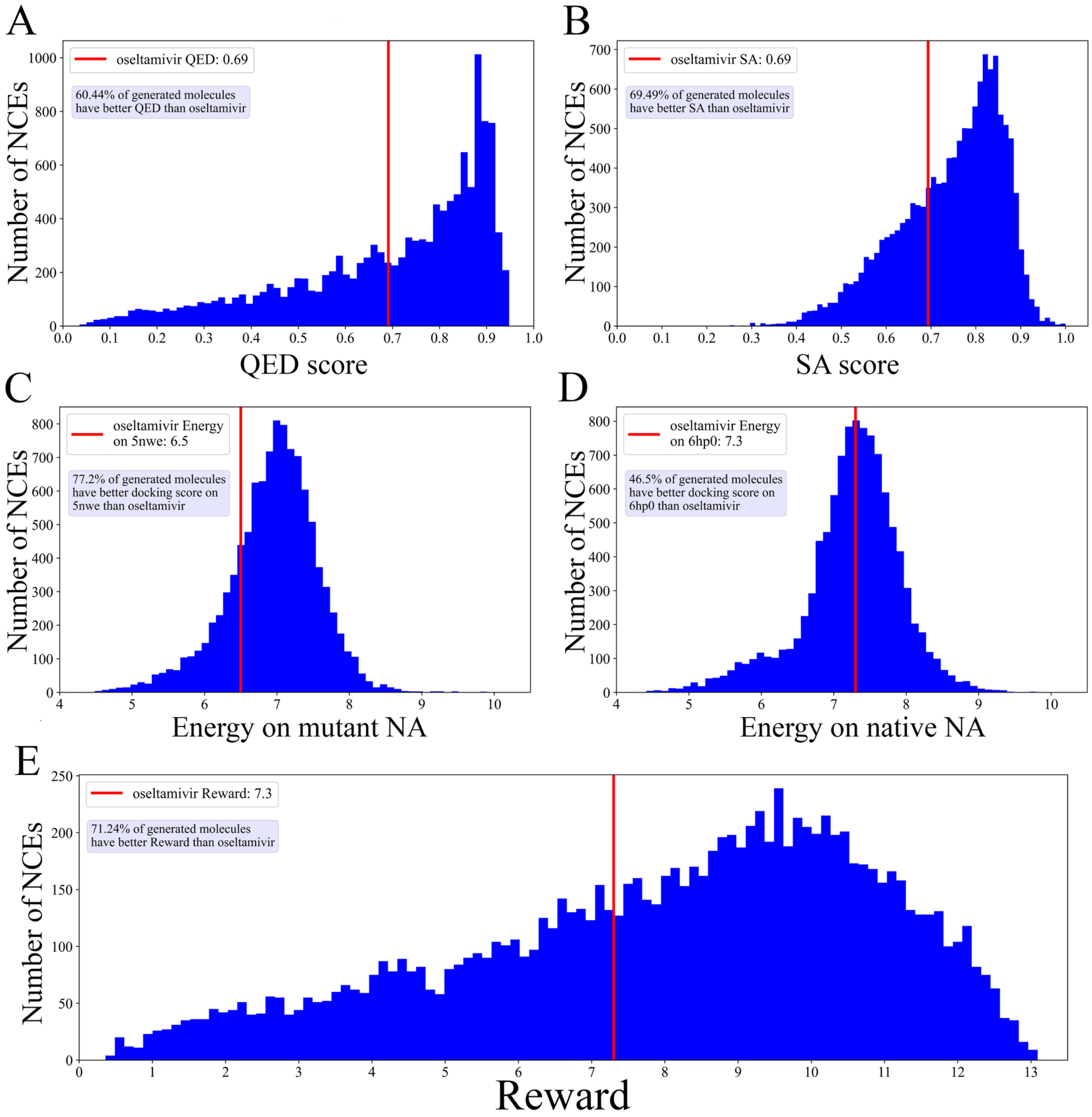

Figure S5. Score distributions of generated NCEs in independent experiment 3. Histograms of QED score (A), SA score (B), docking energies on mutant (C) and native (D) NAs, and reward score (E) relative to oseltamivir (red vertical line).

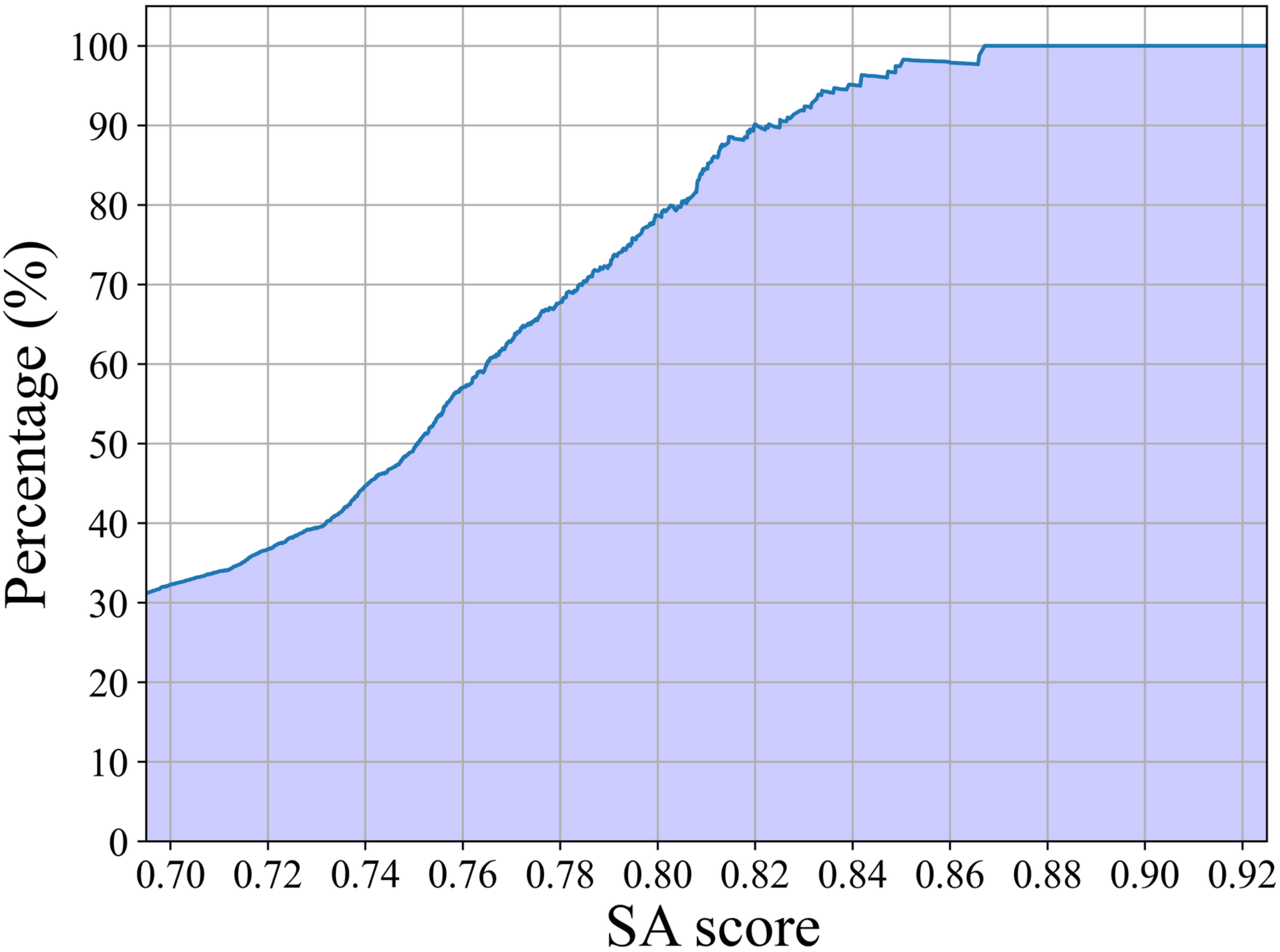

Figure S6. Relationship between synthetic accessibility (SA) score and AiZynthFinder retrosynthesis prediction, showing the percentage of synthesizable NCEs above a given SA score threshold.

**Table S1.** Non sialic acid-like compounds with the neuraminidase inhibition activity (IC50 < 100 uM). Data was extracted from the CHEMBL database from assays with IDs listed below using CHEMBL online filtration tool and furtherly manual filtration.

Assays IDs:

- CHEMBL2051
- CHEMBL6135
- CHEMBL1667684
- CHEMBL2046263
- CHEMBL3559643

| N | Structure | Smiles | Compound Chembl ID | Activity (IC50 or Inhibition%) |
|---|---|---|---|---|
| **1** | 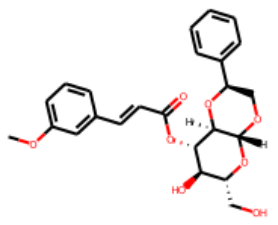 | COc1cccc(/C=C/C(=O)O[C@H]2[C@H](O)[C@@H](CO)O[C@H]3OC[C@H](c4ccccc4)O[C@H]23)c1 | CHEMBL3758438 | 96.9 uM |
| **2** | 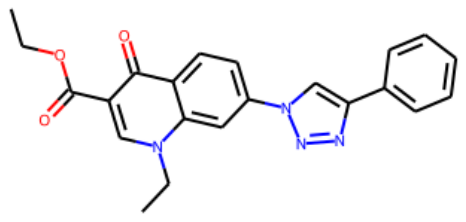 | CCOC(=O)c1cn(CC)c2cc(-n3cc(-c4ccccc4)nn3)ccc2c1=O | CHEMBL3741554 | 56.3% (50 uM) |
| **3** | 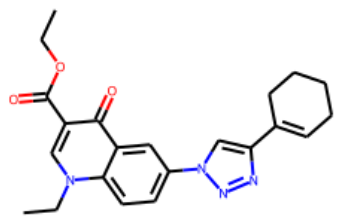 | CCOC(=O)c1cn(CC)c2ccc(-n3cc(C4=CCCCC4)nn3)cc2c1=O | CHEMBL3740548 | 2.6 uM |
| **4** | 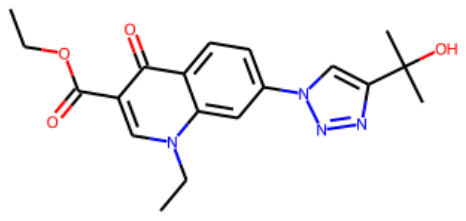 | CCOC(=O)c1cn(CC)c2cc(-n3cc(C(C)(C)O)nn3)ccc2c1=O | CHEMBL3741734 | 62.3% (50 uM) |
| **5** | 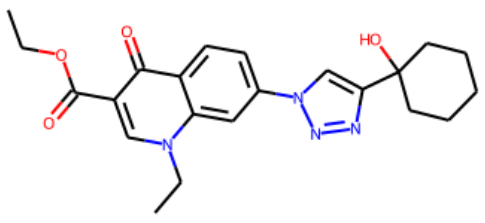 | CCOC(=O)c1cn(CC)c2cc(-n3cc(C4(O)CCCCC4)nn3)ccc2c1=O | CHEMBL3742320 | 57.4% (50 uM) |
| **6** | 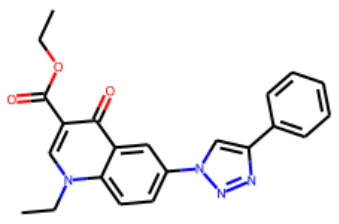 | CCOC(=O)c1cn(CC)c2ccc(-n3cc(-c4ccccc4)nn3)cc2c1=O | CHEMBL3742272 | 89% (50 uM) |
| **7** | 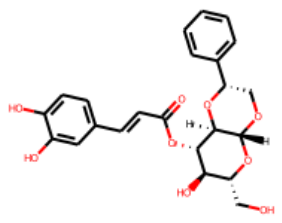 | O=C(/C=C/c1ccc(O)c(O)c1)O[C@H]1[C@H](O)[C@@H](CO)O[C@H]2OC[C@@H](c3ccccc3)O[C@H]12 | CHEMBL3760001 | 62.5 uM |
| **8** | 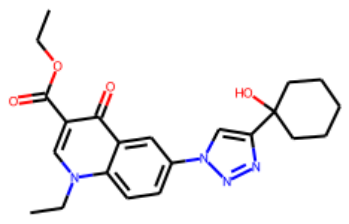 | CCOC(=O)c1cn(CC)c2ccc(-n3cc(C4(O)CCCCC4)nn3)cc2c1=O | CHEMBL3741387 | 57% (50 uM) |
| **9** | 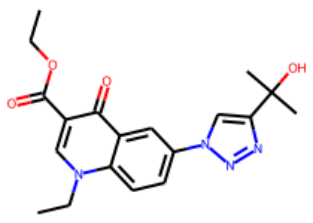 | CCOC(=O)c1cn(CC)c2ccc(-n3cc(C(C)(C)O)nn3)cc2c1=O | CHEMBL3740176 | 59.1%<br>(50 uM) |
| **10** | 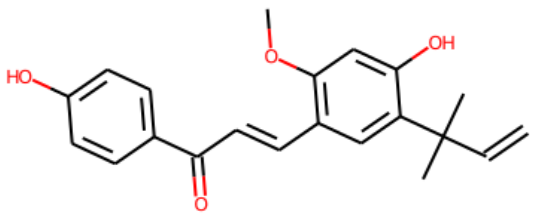 | C=CC(C)(C)c1cc(/C=C/C(=O)c2ccc(O)cc2)c(OC)cc1O | CHEMBL139702 | 56.4 uM |
| **11** | 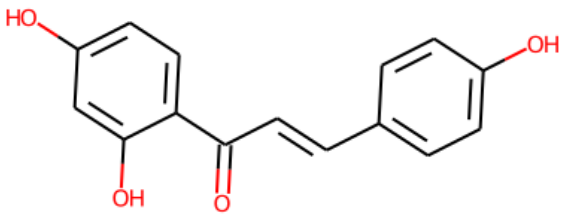 | O=C(/C=C/c1ccc(O)cc1)c1ccc(O)cc1O | CHEMBL129795 | 41.2 uM |
| **12** | 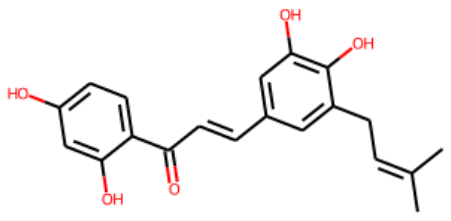 | CC(C)=CCc1cc(/C=C/C(=O)c2ccc(O)cc2O)cc(O)c1O | CHEMBL253677 | 60.1 uM |
| **13** | 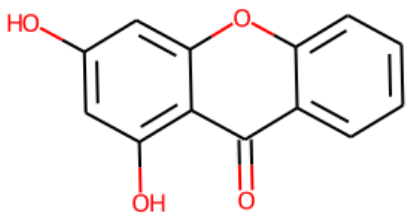 | O=c1c2ccccc2oc2cc(O)cc(O)c12 | CHEMBL388525 | 33.9 uM |
| **14** | 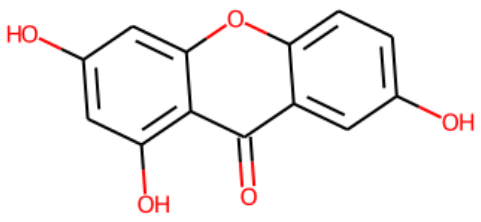 | O=c1c2cc(O)ccc2oc2cc(O)cc(O)c12 | CHEMBL361025 | 37.4 uM |
| **15** | 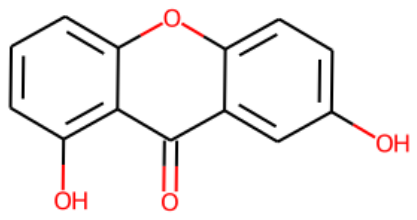 | O=c1c2cc(O)ccc2oc2cccc(O)c12 | CHEMBL389166 | 57 uM |
| **16** | 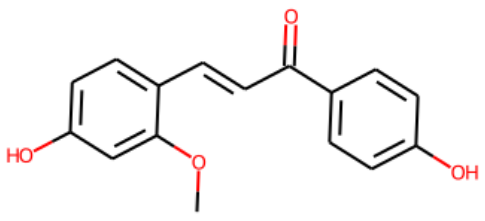 | COc1cc(O)ccc1/C=C/C(=O)c1ccc(O)cc1 | CHEMBL141530 | 9.2 uM |
| **17** | 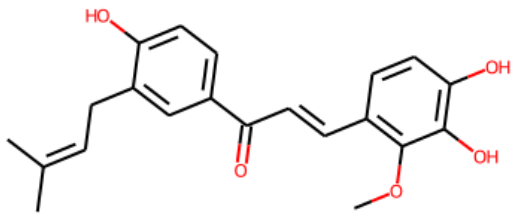 | COc1c(/C=C/C(=O)c2ccc(O)c(CC=C(C)C)c2)ccc(O)c1O | CHEMBL1644932 | 80.7 uM |
| **18** | 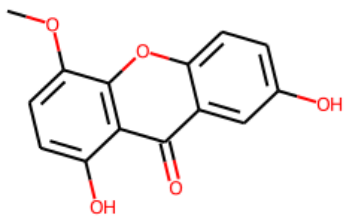 | COc1ccc(O)c2c(=O)c3cc(O)ccc3oc12 | CHEMBL484030 | 36.1 uM |
| **19** | 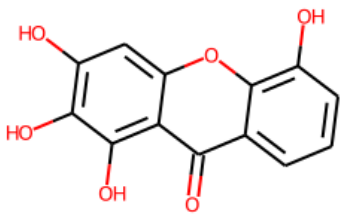 | O=c1c2cccc(O)c2oc2cc(O)c(O)c(O)c12 | CHEMBL2029866 | 41.5 uM |
| **20** | 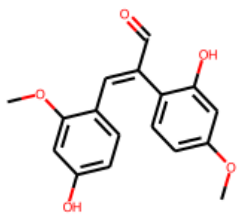 | COc1ccc(/C(C=O)=C\c2ccc(O)cc2OC)c(O)c1 | CHEMBL1271773 | 29.3 uM |
| **21** | 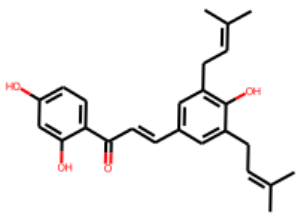 | CC(C)=CCc1cc(/C=C/C(=O)c2ccc(O)cc2O)cc(CC=C(C)C)c1O | CHEMBL508727 | 67.3 uM |
| **22** | 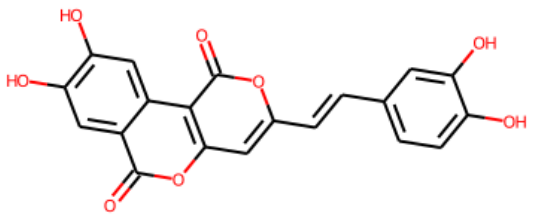 | O=c1oc2cc(/C=C/c3ccc(O)c(O)c3)oc(=O)c2c2cc(O)c(O)cc12 | CHEMBL218423 | 8.8 uM |
| **23** | 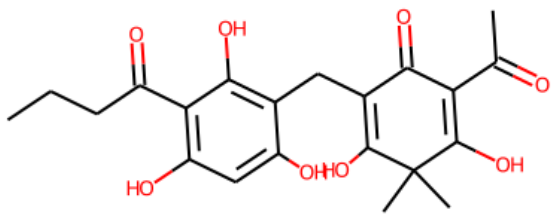 | CCCC(=O)c1c(O)cc(O)c(CC2=C(O)C(C)(C)C(O)=C(C(C)=O)C2=O)c1O | CHEMBL4548268 | 9.2 uM |
| **24** | 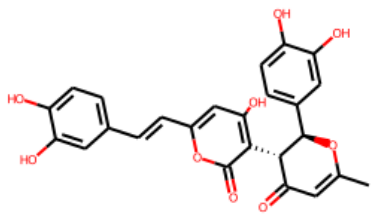 | CC1=CC(=O)[C@H](c2c(O)cc(/C=C/c3ccc(O)c(O)c3)oc2=O)[C@@H](c2ccc(O)c(O)c2)O1 | CHEMBL205945 | 14.2 uM |
| **25** | 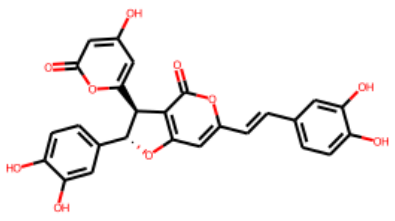 | O=c1cc(O)cc([C@H]2c3c(cc(/C=C/c4ccc(O)c(O)c4)oc3=O)O[C@@H]2c2ccc(O)c(O)c2)o1 | CHEMBL1682260 | 22.9 uM |
| **26** | 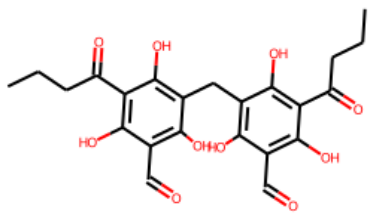 | CCCC(=O)c1c(O)c(C=O)c(O)c(Cc2c(O)c(C=O)c(O)c(C(=O)CCC)c2O)c1O | CHEMBL4442860 | 11.1 uM |
| **27** | 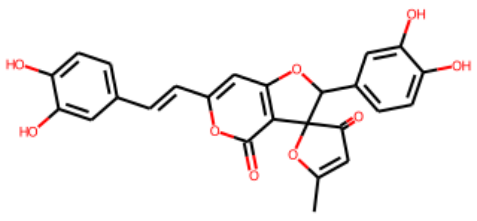 | CC1=CC(=O)C2(O1)c1c(cc(/C=C/c3ccc(O)c(O)c3)oc1=O)OC2c1ccc(O)c(O)c1 | CHEMBL487596 | 20 uM |